\documentclass[journal]{IEEEtran}
\usepackage[T1]{fontenc}
\usepackage{times}
\usepackage{microtype}
\IEEEoverridecommandlockouts

\usepackage{amsmath,amssymb,amsfonts}
\usepackage{amsthm}

\newtheorem{theorem}{Theorem}
\newtheorem{lemma}{Lemma}
\newtheorem{property}{Property}

\usepackage{algpseudocode}
\usepackage{algorithm}
\usepackage{graphicx}
\usepackage{tikz}
\usetikzlibrary{arrows.meta,positioning,calc}
\usepackage{textcomp}
\usepackage{xcolor}
\usepackage{booktabs}
\usepackage{bm}
\usepackage{makecell}
\usepackage{array}
\usepackage{cite}

\def\BibTeX{{\rm B\kern-.05em{\sc i\kern-.025em b}\kern-.08em
    T\kern-.1667em\lower.7ex\hbox{E}\kern-.125emX}}
\begin{document}
\bstctlcite{IEEEauthorlistControl}

\title{Low-Complexity Partially Parallel LCH-FFT Architectures for Reed-Solomon Coding}

\author{
Gefeng Deng,
Zhengyi Jiang,
Anqi Wang,
Zheng Peng,
Yusha Liu,
Zhendong Jia,
and Hanxu Hou%
\thanks{Gefeng Deng, Zheng Peng, and Zhendong Jia are with the University of Electronic Science and Technology of China, Chengdu, China, and also with the Shenzhen Institute for Advanced Study, UESTC, Shenzhen, China (e-mail: gefeng.deng@std.uestc.edu.cn; zheng.peng@uestc.edu.cn; zhendong.jia@std.uestc.edu.cn).}%
\thanks{Zhengyi Jiang is with the Department of Mathematical Sciences, Tsinghua University, Beijing, China~(e-mail: jzy21@tsinghua.org.cn).}%
\thanks{Anqi Wang is with the Department of Automation, Tsinghua University, Beijing, China~(e-mail: wanganqi24@mails.tsinghua.edu.cn).}%
\thanks{Yusha Liu is with the School of Information and Communication Engineering, University of Electronic Science and Technology of China, Chengdu, China (e-mail: yusha.liu@uestc.edu.cn).}%
\thanks{Hanxu Hou is with the Shenzhen University of Advanced Technology, Shenzhen, China (e-mail: houhanxu@163.com).\textit{(Corresponding author: Hanxu Hou.)}}%
}

\maketitle

\begin{abstract}
Reed--Solomon (RS) codes are widely used for error and erasure correction in communication and storage systems. The Lin--Chung--Han fast Fourier transform (LCH-FFT) reduces RS encoding and decoding complexity through fast polynomial evaluation and interpolation. However, butterfly coefficients of LCH-FFT varying across cosets require costly general-purpose finite-field multipliers or replicated constant-multiplication networks in parallel implementations. This overhead limits the resource savings from LCH-FFT's low computational complexity. To address this problem, we derive a matrix factorization that separates coefficient translation from fixed FFT and IFFT kernels. We develop a modified recursive multiplication transform (MRMT) that reuses intermediate results to reduce the arithmetic cost of translation. The proposed architectures eliminate general-purpose multipliers and reduce constant-multiplication hardware by sharing one MRMT unit across parallel kernels. We develop parallel architectures for systematic encoding, syndrome computation, and Chien search. We present field-programmable gate array (FPGA) and application-specific integrated circuit (ASIC) implementations of $(256,240)$ RS encoders over $\mathbb F_{2^8}$ with 32- and 64-symbol parallelism. Compared with FFT-based encoders and encoders based on matrix decomposition at equal parallelism, the proposed FPGA encoders use 15.21\%--40.41\% fewer lookup tables (LUTs) after routing. The 64-symbol-parallel ASIC encoder reduces post-route cell area by 43.46\%--60.14\% and estimated power by 47.02\%--55.43\% relative to these baselines.
\end{abstract}

\begin{IEEEkeywords}
Reed--Solomon (RS) codes, Lin--Chung--Han fast Fourier transform (LCH-FFT), matrix factorization, partially parallel architectures.

\end{IEEEkeywords}

\section{Introduction}

\IEEEPARstart{R}{eed--Solomon} (RS) codes are a class of maximum distance separable (MDS) codes with strong error and erasure correction capabilities~\cite{Reed1960,WickerBhargava1994}.
They are widely used in communication and storage systems~\cite{Plank1997,HsuWuYeo2006}.
RS encoding generates parity symbols from information symbols. During algebraic decoding, syndrome computation checks whether the received symbols satisfy the parity-check conditions. A key-equation solver then determines an error-locator polynomial, whose roots are found by Chien search to identify the error locations. Encoding, syndrome computation, and Chien search involve numerous finite-field operations and account for a substantial portion of the computational complexity of RS encoding and decoding.

In RS encoder and decoder implementations, parallel architectures process multiple symbols concurrently to meet high throughput requirements~\cite{HsuWang1997,Sarwate2001,Zheng2020GRS,Liu2023RSCompiler}. However, fully parallel implementations require many arithmetic units and may cause routing congestion. Partially parallel architectures therefore reuse hardware across successive groups of symbols to reduce hardware and routing costs~\cite{Tang2024VLSI}. Within these architectures, general-purpose finite-field multipliers support two variable operands and combine polynomial multiplication with modular reduction in a polynomial-basis implementation. Constant multipliers have one operand fixed at design time and use fixed exclusive-OR (XOR) networks, typically requiring substantially less logic~\cite{Tang2024VLSI}.

Reducing the number of finite-field operations can further lower the hardware cost of parallel architectures. Previous studies have exploited the structure of parity-check matrices and the Reed--Muller (RM) transform to simplify syndrome computation and derive fast encoding and decoding algorithms~\cite{Yu2020Fast,Tang2022Fast,Yu2023Reed}. For hardware implementation, Tang and Zhang used Vandermonde matrix decomposition (VMD) to reduce the number of constant multipliers in partially parallel Chien search~\cite{Tang2024VLSI}. Zhang \emph{et al.} combined a fixed RM-based kernel with translation matrices for partially parallel syndrome computation and Chien search~\cite{Zhang2026RM}. However, their scheme reuses complete translation matrices without combining recursive computation with sharing across parallel kernels to further reduce translation hardware.

Polynomial evaluation and interpolation algorithms based on finite-field fast Fourier transforms (FFTs) offer a way to further reduce RS encoding and decoding complexity~\cite{WickerBhargava1994,Lin2016RS}. Previous studies have applied finite-field transforms to RS decoding~\cite{Miller1980} and developed prime-factor FFTs~\cite{Truong2006}, cyclotomic FFTs~\cite{Chen2009}, and additive FFTs~\cite{Cantor1989,Gao2010,Li2018FAFFT}. In particular, Lin \emph{et al.} introduced the Lin--Chung--Han FFT (LCH-FFT) using a novel polynomial basis, achieving $O(N\log_2N)$ complexity for both $N$-point FFTs and IFFTs over binary extension fields~\cite{Lin2016TIT,Lin2016RS}. Subsequent studies developed efficient RS encoding and decoding algorithms based on this transform~\cite{Tang2020,Han2021,TangHan2022,TangChenHan2024,Chen2026LCHErasure}. For hardware implementation, Chen \emph{et al.} presented architectures for LCH-FFT-based encoders and a complete decoder~\cite{Chen2025LCHArch}. However, butterfly coefficients vary across cosets in partially parallel LCH-FFT architectures. A direct implementation (GenMul-FFT) handles this variation with general-purpose multipliers. We also implement a selectable-constant FFT (SelConst-FFT) baseline that exploits the affine dependence of these coefficients on the coset index to form each product by selecting and summing fixed constant products. Although SelConst-FFT avoids general-purpose multipliers, both implementations duplicate the circuitry for handling varying coefficients across parallel kernels, resulting in substantial hardware overhead.

To reduce this overhead, we propose a partially parallel LCH-FFT architecture that separates coefficient translation from fixed FFT/IFFT kernels and implements the translation using a shared modified recursive multiplication transform (MRMT) unit.

The main contributions of this paper are summarized as follows.

\begin{enumerate}
    \item[(1)]
    We derive a factorization of LCH-FFT matrices for different cosets based on coefficient translation in the novel polynomial basis. Using this factorization, we express FFT and IFFT operations over different cosets as combinations of coefficient translation and fixed transform kernels, allowing parallel kernels to share the translation.

    \item[(2)]
    We develop a recursive MRMT implementation for coefficient translation that reuses intermediate results to reduce the multiplications and additions required by direct matrix evaluation. We design a shared configurable MRMT unit for systematic encoding and syndrome computation and a shared Gray-update MRMT unit for Chien search. These architectures eliminate general-purpose finite-field multipliers and reduce the constant-multiplication networks replicated across parallel FFT/IFFT kernels.

    \item[(3)]
    We design and implement field-programmable gate array (FPGA) circuits for systematic encoding, syndrome computation, and Chien search, and application-specific integrated circuit (ASIC) encoders, over $\mathbb F_{2^8}$ with parallelism $P=32$ and $P=64$. Compared with FFT-based encoders and encoders based on matrix decomposition at the same parallelism, the proposed FPGA encoders reduce post-route lookup table (LUT) utilization by 15.21\%--40.41\%, while the proposed ASIC encoder at $P=64$ reduces post-route cell area by 43.46\%--60.14\% and estimated power by 47.02\%--55.43\%.
\end{enumerate}

The remainder of this paper is organized as follows.
Section~\ref{sec:preliminary} reviews RS codes, the LCH-FFT algorithm, and the parallel processing model.
Section~\ref{sec:translation_equivalent} derives the coefficient-translation relations, and Section~\ref{sec:mrmt_arch} presents the MRMT-based architecture.
Section~\ref{sec:rs_applications} describes its applications to RS encoding, syndrome computation, and Chien search.
Section~\ref{sec:complexity} presents the complexity analysis and hardware implementation results.

\section{Preliminaries}
\label{sec:preliminary}

In this section, we introduce the RS code model, binary evaluation order, and normalized novel polynomial basis, followed by the LCH-FFT matrices and parallel processing model.

\subsection{RS Codes and Binary Evaluation Order}

Let $q$ be a positive integer. An $(n,k)$ RS code over $\mathbb F_{2^q}$ ($n\le2^q$) has $k$ data symbols and $r=n-k$ parity symbols.
The minimum Hamming distance is $r+1$, giving an error-correction capability of $t=\lfloor r/2\rfloor$ symbols.

\begin{figure}[!t]
\centering
\includegraphics[width=\columnwidth]{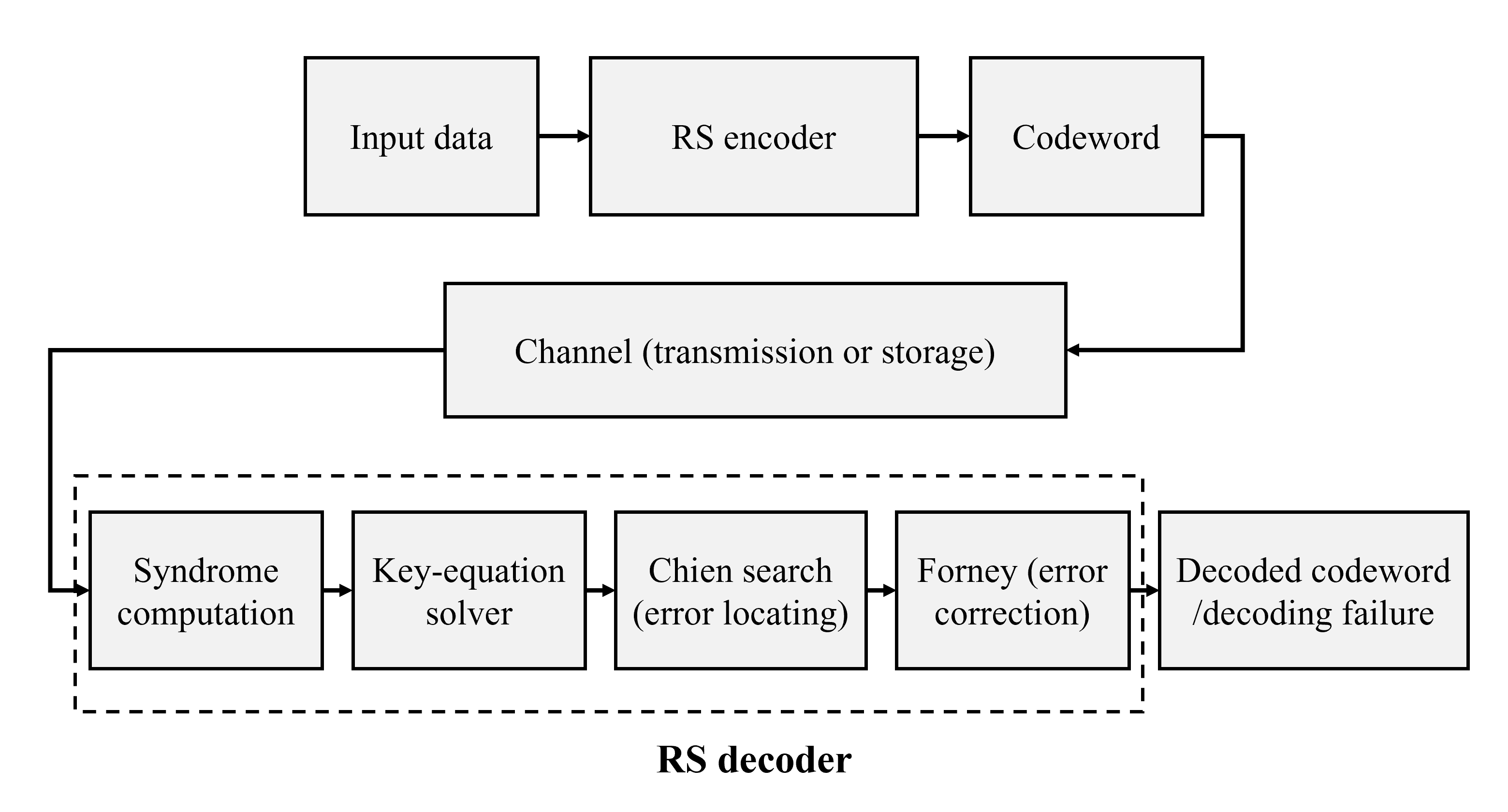}
\caption{Basic RS encoding and decoding process.}
\label{fig:rs_coding_flow}
\end{figure}

As shown in Fig.~\ref{fig:rs_coding_flow}, systematic encoding adds $r$ parity symbols to $k$ information symbols to form an $n$-symbol codeword.
In the LCH-FFT-based decoder, syndrome computation supplies evaluations on the base subspace to the frequency-domain modular approach (FDMA) for solving the key equation~\cite{TangHan2022,Chen2025LCHArch}. The resulting evaluations of the error-locator polynomial are interpolated to obtain its coefficients in the novel polynomial basis. Chien search uses these coefficients to identify the error locations, after which the error magnitudes are computed to correct the received symbols. We focus on the hardware implementation of systematic encoding, syndrome computation, and Chien search.

To describe polynomial evaluation and interpolation in these operations, we index the field elements in binary order using a fixed ordered $\mathbb F_2$-basis $\mathbf v=(v_0,v_1,\ldots,v_{q-1})$.
For $0\le i<2^q$, write $i=\sum_{\ell=0}^{q-1}i_\ell2^\ell$ in binary and define
\begin{align}
\omega_i=\sum_{\ell=0}^{q-1} i_\ell v_\ell,\quad i_\ell\in \{0,1\}.
\label{eq_2_omega_i}
\end{align}
The binary-ordered sequence $(\omega_0,\omega_1,\ldots)$ exposes the additive-subspace structure used by fast transforms and RM decompositions~\cite{Yu2023Reed,Lin2016TIT}.
With the evaluation points ordered as above, the full-field evaluation RS code of length $n_0=2^q$ has the Vandermonde parity-check matrix
\begingroup
\begin{align}
\mathbf H
=
\operatorname{Vand}_r
(\omega_0,\omega_1,\ldots,\omega_{n_0-1}),
\label{eq_2_H_def}
\end{align}
\endgroup
where $H_{i,j}=\omega_j^i$ for $0\le i<r$ and $0\le j<n_0$, with $\omega_j^0=1$ even when $\omega_j=0$. Setting the last $n_0-n$ information symbols to zero and deleting their coordinates gives a shortened code of length $n$ ($r<n\le n_0$) and dimension $k=n-r$. The parity-check matrix of the shortened code is obtained by deleting the columns of $\mathbf H$ corresponding to the removed coordinates.
The algebraic properties of these matrices are discussed in~\cite{Yu2023Reed}.

\subsection{Novel Polynomial Basis and LCH-FFT Matrices}

The LCH-FFT uses the following novel polynomial basis~\cite{Lin2016TIT}.
For $k\in\{0,1,\ldots,q\}$, let $V_0=\{0\}$, and for $k\ge1$, let $V_k=\mathrm{Span}_{\mathbb F_2}\{v_0,\ldots,v_{k-1}\}$. Define $s_k(x)=\prod_{a\in V_k}(x-a)$ as the associated subspace polynomial.
The subspace $V_k$ contains $2^k$ elements, with $s_0(x)=x$ and $V_q=\mathbb F_{2^q}$.
For $0\le k<q$, define $\bar{s}_k(x)=s_k(x)/s_k(v_k)$, whose denominator is nonzero because $v_k\notin V_k$.
For $i=\sum_{\ell=0}^{q-1} i_\ell 2^\ell$, the $i$-th polynomial in the novel basis is
\begin{align}
X_i(x)=\prod_{\ell=0}^{q-1}\bigl(\bar{s}_\ell(x)\bigr)^{i_\ell}.
\label{eq_2_novel-basis}
\end{align}
Since each $X_i(x)$ has degree $i$, $\mathbb X=(X_0(x),X_1(x),\ldots,X_{2^q-1}(x))$ forms a basis for the space of polynomials of degree less than $2^q$.
For a polynomial expressed in this normalized basis, LCH-FFT efficiently computes its values over an additive subspace or one of its cosets, while IFFT recovers its coefficients in this basis from those values.

For a transform length $N=2^u$ with $0\le u\le q$, represent $D(x)=\sum_{i=0}^{N-1}d_iX_i(x)$ by the coefficient row vector $\mathbf D=[d_0,d_1,\ldots,d_{N-1}]$, where $d_i\in\mathbb F_{2^q}$.
On the coset $\omega_{\beta N}+V_u$, where $0\le\beta<C$ and $C=2^{q-u}=n_0/N$, the evaluation vector is
\begin{align*}
\boldsymbol{\Psi}_{\beta}^{(N)}
=
\bigl[D(\omega_{\beta N}),D(\omega_{\beta N+1}),\ldots,D(\omega_{\beta N+N-1})\bigr].
\end{align*}
Equivalently,
\begin{align}
\boldsymbol{\Psi}_{\beta}^{(N)}
=
\mathbf D\,\mathbf M_{\beta}^{(N)},
\label{eq:evaluation}
\end{align}
where $\mathbf M_{\beta}^{(N)}$ is the LCH-FFT evaluation matrix with entries
\[
\bigl(\mathbf M_{\beta}^{(N)}\bigr)_{a,b}
=
X_a(\omega_{\beta N+b}),\qquad 0\le a,b<N .
\]
Denote the fast computation of $\mathbf D\mathbf M_{\beta}^{(N)}$ by $\operatorname{FFT}_{N}(\mathbf D,\omega_{\beta N})$ and its inverse by $\operatorname{IFFT}_{N}(\boldsymbol{\Psi}_{\beta}^{(N)},\omega_{\beta N})=\mathbf D$. Algorithms~\ref{alg:FFT} and~\ref{alg:IFFT} compute these transforms in $O(N\log N)$ field operations.

\begin{algorithm}[t]
\caption{\textsc{LCH-FFT}$(\mathbf D,\omega_{\beta N})$}
\label{alg:FFT}
\hspace*{0.5em}\textbf{Input}:
$\mathbf D=(d_0,d_1,\ldots,d_{N-1})$, $N=2^\ell$, and $\alpha=\omega_{\beta N}$.\\
\hspace*{0.5em}\textbf{Output}:
$\boldsymbol{\Psi}_{\beta}^{(N)}=(U_0,U_1,\ldots,U_{N-1})$, where $U_i=D(\omega_i+\alpha)$.
\begin{algorithmic}[1]
\If{$\ell=0$}
    \State \Return $d_0$.
\EndIf
\For{$i=0$ \textbf{to} $2^{\ell-1}-1$}
    \State $g_i^{(0)}\gets d_i+\dfrac{s_{\ell-1}(\alpha)}{s_{\ell-1}(v_{\ell-1})}\,d_{i+2^{\ell-1}}$.
    \State $g_i^{(1)}\gets g_i^{(0)}+d_{i+2^{\ell-1}}$.
\EndFor
\State $\mathbf U^{(0)}\gets \textsc{LCH-FFT}\big((g_0^{(0)},\ldots,g_{2^{\ell-1}-1}^{(0)}),\alpha\big)$.
\State $\mathbf U^{(1)}\gets \textsc{LCH-FFT}\big((g_0^{(1)},\ldots,g_{2^{\ell-1}-1}^{(1)}),v_{\ell-1}+\alpha\big)$.
\State \Return $\boldsymbol{\Psi}_{\beta}^{(N)}\gets(\mathbf U^{(0)},\mathbf U^{(1)})$.
\end{algorithmic}
\end{algorithm}

\begin{algorithm}[t]
\caption{\textsc{LCH-IFFT}$(\boldsymbol{\Psi}_{\beta}^{(N)},\omega_{\beta N})$}
\label{alg:IFFT}
\hspace*{0.5em}\textbf{Input}:
$\boldsymbol{\Psi}_{\beta}^{(N)}=(U_0,U_1,\ldots,U_{N-1})$, $N=2^\ell$, and $\alpha=\omega_{\beta N}$.\\
\hspace*{0.5em}\textbf{Output}:
$\mathbf D=(d_0,d_1,\ldots,d_{N-1})$, such that $\textsc{LCH-FFT}(\mathbf D,\alpha)=\boldsymbol{\Psi}_{\beta}^{(N)}$.
\begin{algorithmic}[1]
\If{$\ell=0$}
    \State \Return $U_0$.
\EndIf
\State $\mathbf g^{(0)}\gets \textsc{LCH-IFFT}\big((U_0,\ldots,U_{2^{\ell-1}-1}),\alpha\big)$.
\State $\mathbf g^{(1)}\gets \textsc{LCH-IFFT}\big((U_{2^{\ell-1}},\ldots,U_{N-1}),v_{\ell-1}+\alpha\big)$.
\For{$i=0$ \textbf{to} $2^{\ell-1}-1$}
    \State $d_{i+2^{\ell-1}}\gets g_i^{(0)}+g_i^{(1)}$.
    \State $d_i\gets g_i^{(0)}+\dfrac{s_{\ell-1}(\alpha)}{s_{\ell-1}(v_{\ell-1})}\,d_{i+2^{\ell-1}}$.
\EndFor
\State \Return $\mathbf D$.
\end{algorithmic}
\end{algorithm}

\subsection{Partially Parallel LCH-FFT over Multiple Cosets}

The $N$-point FFT/IFFT evaluates or interpolates a polynomial on a single coset. For partially parallel processing, we group the cosets and reuse the same transform kernels across groups. This grouping uses the following partition of the field into $C$ additive cosets of size $N=2^u$:
\[
\mathbb F_{2^q}
=
\bigcup_{\beta=0}^{C-1}(\omega_{\beta N}+V_u).
\]
The datapath processes $P$ symbols per group using $B=P/N$ parallel $N$-point FFT/IFFT kernels. We assume that $B$ is a power of two and $B\le C$. The full-field mother code contains $C/B$ groups. For actual code length $n\le n_0$, the number of groups is $G=\lceil n/P\rceil$, with $G\le C/B$.

The parallel datapath computes the following family of coset transforms:
\begingroup
\[
\left\{
\mathbf M_{\beta}^{(N)},\,
\bigl(\mathbf M_{\beta}^{(N)}\bigr)^{-1}
\right\}_{\beta=0}^{C-1}.
\]
\endgroup
 These transforms have the same butterfly structure, but their coefficients depend on the coset index $\beta$. If each kernel handles this dependence separately, the coefficient-processing circuits are replicated $B$ times. The next section derives a factorization that separates the common offset from the fixed kernels.

\section{Coefficient Translation for LCH-FFT}
\label{sec:translation_equivalent}

In this section, we factor each coset evaluation matrix into a translation matrix and a fixed transform matrix by coefficient translation in the novel polynomial basis, and derive the recursive structure for MRMT.

\subsection{Recursive Coefficient Translation}
\label{subsec:translation_matrix}

Consider the previously defined polynomial $D(x)$ with coefficient vector $\mathbf D$.
For $0\le\beta<C$, define the coset offset $\eta_\beta=\omega_{\beta N}$.
The set $\{\eta_\beta:0\le\beta<C\}$ contains one representative for each additive coset of $V_u$ in $\mathbb F_{2^q}$.

For a coset offset $\eta=\eta_\beta$, define the translated polynomial $(\tau_\eta D)(x)=D(x+\eta)$.
Translation preserves polynomial degree, and $\{X_a(x)\}_{a=0}^{N-1}$ forms a basis for the space of polynomials of degree less than $N$. Therefore, there is a unique coefficient vector $\mathbf D^{(\eta)}=[d_0^{(\eta)},d_1^{(\eta)},\ldots,d_{N-1}^{(\eta)}]$ such that
\[
D(x+\eta)=\sum_{a=0}^{N-1}d_a^{(\eta)}X_a(x).
\]
Since translation is linear in $D$, we define the $N\times N$ coefficient translation matrix $\mathbf T_\eta^{(N)}$ by
\begingroup
\[
\mathbf D^{(\eta)}=\mathbf D\mathbf T_\eta^{(N)}
\]
\endgroup
 for all coefficient vectors. Its entry in row $a$ and column $b$ is the coefficient of $X_b(x)$ in the expansion of $X_a(x+\eta)$.

\begin{theorem}[Recursive Structure of Coefficient Translation]
\label{thm:T_recursion}
Let $N=2^u$, where $0\le u\le q$.
For any coset offset $\eta=\eta_\beta$ defined above, the translation matrix satisfies
\[
\mathbf T_\eta^{(1)}=[1].
\]
For $h=2^v,\quad 0\le v<u$,
\begin{align}
\mathbf T_\eta^{(2h)}
=
\begin{bmatrix}
\mathbf T_\eta^{(h)} & \mathbf 0\\
X_h(\eta)\mathbf T_\eta^{(h)} & \mathbf T_\eta^{(h)}
\end{bmatrix}.
\label{eq:T_recursion}
\end{align}
\end{theorem}

\begin{proof}
The case $N=1$ is immediate. For $N>1$, set $h=N/2$ and write $D(x)$ as
\[
D(x)=D_0(x)+X_h(x)D_1(x),
\]
where $D_0(x)$ and $D_1(x)$ are represented by the first and second halves of $\mathbf D$, respectively.
Since $h=2^v$ and $0\le v<u$, the basis polynomial at this recursion level satisfies $X_h(x)=X_{2^v}(x)=\bar{s}_v(x)$.
As a normalized subspace polynomial over a field of characteristic two, $\bar{s}_v(x)$ is additive:
\[
X_h(x+\eta)=X_h(x)+X_h(\eta).
\]
Hence,
\begin{align*}
&D(x+\eta)
=D_0(x+\eta)+X_h(x+\eta)D_1(x+\eta) \\
&=\bigl(D_0(x+\eta)+X_h(\eta)D_1(x+\eta)\bigr)
  +X_h(x)D_1(x+\eta).
\end{align*}
By the definition of $\mathbf T_{\eta}^{(h)}$, the coefficient vectors of $D_0(x+\eta)$ and $D_1(x+\eta)$ are obtained by right-multiplying their respective original coefficient vectors by $\mathbf T_{\eta}^{(h)}$.
Thus, for $\mathbf D=[\mathbf D_0,\mathbf D_1]$,
\[
\mathbf D^{(\eta)}
=
[\mathbf D_0\mathbf T_{\eta}^{(h)}
+X_h(\eta)\mathbf D_1\mathbf T_{\eta}^{(h)},\,
\mathbf D_1\mathbf T_{\eta}^{(h)}],
\]
which is equivalent to Eq.~\eqref{eq:T_recursion}.
\end{proof}

The MRMT coefficient $X_h(\eta)$ is the multiplication factor for updates between branches of the recursive MRMT unit.
The translation matrices inherit the group structure of additive translations over $\mathbb F_{2^q}$.

\begin{property}[Translation Group]
\label{prop:translation_group}
Let $\mathbf I^{(N)}$ denote the $N\times N$ identity matrix. For any coset indices $a,b\in\{0,1,\ldots,C-1\}$, with $\oplus$ denoting bitwise XOR, the translation matrices satisfy
\begin{align}
\mathbf T_{0}^{(N)} &= \mathbf I^{(N)}, \label{eq:T_identity}\\
\mathbf T_{\eta_a}^{(N)}\mathbf T_{\eta_b}^{(N)}
&= \mathbf T_{\eta_{a\oplus b}}^{(N)}, \label{eq:T_composition}\\
\mathbf T_{\eta_a}^{(N)}\mathbf T_{\eta_a}^{(N)}
&= \mathbf I^{(N)}. \label{eq:T_involution}
\end{align}
\end{property}

\begin{proof}
Polynomial translation satisfies $\tau_0D=D$ and $\tau_{\eta_b}\tau_{\eta_a}D(x)=D(x+\eta_a+\eta_b)$. Because $\eta_a+\eta_b=\eta_{a\oplus b}$ under the binary indexing, the first two identities follow. Setting $a=b$ gives the involution identity in characteristic two.
\end{proof}

\subsection{FFT and IFFT Factorization}
\label{subsec:fixed_kernel_forms}

The following theorem relates the LCH-FFT matrices of two cosets through the translation between their representatives.

\begin{theorem}[Relation Between Coset LCH-FFT Matrices]
\label{thm:coset_matrix_relation}
For any two coset indices $i,j\in\{0,1,\ldots,C-1\}$, let $\delta=i\oplus j$.
Under the binary indexing of field elements, the corresponding coset representatives satisfy $\eta_\delta=\eta_i+\eta_j$, where $\eta_\ell=\omega_{\ell N}$.
Then
\begin{align}
\mathbf M_{j}^{(N)}
=
\mathbf T_{\eta_\delta}^{(N)}\mathbf M_i^{(N)}.
\label{eq:coset_matrix_relation}
\end{align}
In particular, for $i=0$,
\begin{align}
\mathbf M_{\beta}^{(N)}
=
\mathbf T_{\eta_\beta}^{(N)}\mathbf M_0^{(N)}.
\label{eq:M_beta_factorization}
\end{align}
\end{theorem}

\begin{proof}
For $0\le b<N$, the $b$-th evaluation point in the $j$-th coset satisfies
\[
\omega_{jN+b}
=
\omega_{iN+b}+\eta_\delta,
\qquad
\eta_\delta=\omega_{\delta N},
\]
because $N$ is a power of two and the nonzero bits of $b$ and $\delta N$ occupy disjoint positions.
Thus, for any polynomial $D(x)$,
\[
D(\omega_{jN+b})
=
D(\omega_{iN+b}+\eta_\delta)
=
(\tau_{\eta_\delta}D)(\omega_{iN+b}).
\]
The coefficient vector of $\tau_{\eta_\delta}D$ is $\mathbf D\mathbf T_{\eta_\delta}^{(N)}$.
It follows that
\[
\mathbf D\mathbf M_j^{(N)}
=
(\mathbf D\mathbf T_{\eta_\delta}^{(N)})\mathbf M_i^{(N)}
=
\mathbf D\mathbf T_{\eta_\delta}^{(N)}\mathbf M_i^{(N)}.
\]
Since this equality holds for every coefficient vector $\mathbf D$, Eq.~\eqref{eq:coset_matrix_relation} follows.
Setting $i=0$ gives Eq.~\eqref{eq:M_beta_factorization}.
\end{proof}

For the parallel architecture that processes cosets in groups, write $\beta=gB+b$, where $0\le g<G$ is the group index and $0\le b<B$ selects a fixed FFT/IFFT kernel. Since the nonzero bits of $gB$ and $b$ occupy disjoint positions, Eq.~\eqref{eq:coset_matrix_relation} gives
\begin{align*}
\mathbf M_{gB+b}^{(N)}
=
\mathbf T_{\eta_{gB}}^{(N)}\mathbf M_b^{(N)}.
\end{align*}
Thus, $g$ determines the shared translation for each group, while $b$ selects the fixed kernel.
The matrix relation in Eq.~\eqref{eq:M_beta_factorization} allows the coset LCH-FFT to be expressed in terms of a fixed FFT kernel:
\begin{align}
\operatorname{FFT}_{N}(\mathbf D,\omega_{\beta N})
=
\operatorname{FFT}_{N}(\mathbf D\mathbf T_{\eta_\beta}^{(N)},0).
\label{eq:FFT_translation_equivalence}
\end{align}
Similarly, since $\mathbf T_{\eta_\beta}^{(N)}$ is an involutory matrix, the inverse matrix satisfies
\begin{align}
\bigl(\mathbf M_{\beta}^{(N)}\bigr)^{-1}
=
\bigl(\mathbf M_0^{(N)}\bigr)^{-1}\mathbf T_{\eta_\beta}^{(N)}.
\label{eq:IFFT_factorization}
\end{align}
Therefore, the coset IFFT can be written as
\begin{align}
\operatorname{IFFT}_{N}(\boldsymbol{\Psi},\omega_{\beta N})
=
\operatorname{IFFT}_{N}(\boldsymbol{\Psi},0)\mathbf T_{\eta_\beta}^{(N)}.
\label{eq:IFFT_translation_equivalence}
\end{align}

Coefficient translation is applied before the fixed FFT and after the fixed IFFT.
The matrices $\mathbf M_b^{(N)}$ and $(\mathbf M_b^{(N)})^{-1}$ correspond to the $b$-th $N$-point LCH-FFT and IFFT kernels, respectively. Their coefficients depend only on the kernel index $b$ and remain fixed as the group index $g$ changes.

\section{MRMT Implementation of Coefficient Translation}
\label{sec:mrmt_arch}

In this section, we present the recursive MRMT implementation for coefficient translation, including a configurable unit for encoding and syndrome computation and a Gray-update unit for Chien search.

\subsection{Recursive MRMT Implementation}
\label{subsec:mrmt_realization}

Let $\mathbf X$ be a row vector of length $N$. According to Theorem~\ref{thm:T_recursion}, MRMT computes
$
\mathbf Y=\mathbf X\mathbf T_{\eta}^{(N)}.
$
Partitioning $\mathbf X$ into two equal halves, $\mathbf X=[\mathbf X_0,\mathbf X_1]$, where both $\mathbf X_0$ and $\mathbf X_1$ have length $N/2$, gives
\[
\mathbf Y
=
[\mathbf X_0\mathbf T_{\eta}^{(N/2)}
+
X_{N/2}(\eta)\mathbf X_1\mathbf T_{\eta}^{(N/2)},\;
\mathbf X_1\mathbf T_{\eta}^{(N/2)}].
\]
We derive the LCH-FFT translation recursion in Eq.~\eqref{eq:T_recursion} from the additivity of the normalized subspace polynomials. Unlike the direct monomial-basis matrix computation in~\cite{Zhang2026RM}, the resulting MRMT reuses $\mathbf X_1\mathbf T_{\eta}^{(N/2)}$ across both output branches, reducing the required multiplications and additions.

For a fixed basis offset $\eta=\omega_{2^\ell N}$ with $0\le\ell<q-u$, let $L\in\{N/2,N/4,\ldots,1\}$ denote the basis polynomial index at each recursion level. All coefficients $X_L(\eta)$ are then constants known at design time.
Each constant multiplication is a binary linear map and can be implemented as an XOR network optimized during synthesis.

\begin{lemma}[Decomposition of MRMT Coefficients]
\label{lem:basis_constant_decomposition}
Let $h=2^v$ ($0\le v<u$) be a power of two appearing in the recursion for $\mathbf T_{\eta}^{(N)}$.
Suppose that the architecture supports $C$ coset offsets. For $0\le\beta<C$, let $d=\lceil\log_2 C\rceil$ and write the binary expansion of $\beta$ as
\begingroup
\[
\beta
=
\sum_{\ell=0}^{d-1}b_{\beta,\ell}2^\ell,
\qquad b_{\beta,\ell}\in\{0,1\}.
\]
\endgroup
 From $\eta_{\beta}=\omega_{\beta N}$ and $\eta_{2^\ell}=\omega_{2^\ell N}$, we obtain
\begingroup
\[
\eta_{\beta}
=
\sum_{\ell=0}^{d-1}b_{\beta,\ell}\eta_{2^\ell}.
\]
\endgroup
 The MRMT coefficients then satisfy
\begingroup
\[
X_h(\eta_\beta)
=
\sum_{\ell=0}^{d-1}
b_{\beta,\ell}X_h(\eta_{2^\ell}).
\]
\endgroup
 Thus, for any $x\in\mathbb F_{2^q}$,
\begingroup
\begin{align}
X_h(\eta_\beta)x
=
\sum_{\ell=0}^{d-1}
b_{\beta,\ell}
\bigl(X_h(\eta_{2^\ell})x\bigr).
\label{eq:eq_mrmt_coef_decomp}
\end{align}
\endgroup
\end{lemma}

\begin{proof}
Since $h=2^v$, the definition of the novel polynomial basis gives $X_h(x)=\bar{s}_v(x)$.
Subspace polynomials over a field of characteristic two are additive, and normalization by the nonzero constant $s_v(v_v)$ preserves this property.
Therefore, for any $\eta_1,\eta_2\in\mathbb F_{2^q}$,
$
X_h(\eta_1+\eta_2)=X_h(\eta_1)+X_h(\eta_2).
$
Substituting the binary expansion of the coset offset gives
\begingroup
\[
X_h(\eta_\beta)
=
X_h\left(\sum_{\ell=0}^{d-1}b_{\beta,\ell}\eta_{2^\ell}\right)
=
\sum_{\ell=0}^{d-1}
b_{\beta,\ell}X_h(\eta_{2^\ell}).
\]
\endgroup
Multiplying both sides by $x\in\mathbb F_{2^q}$ gives Eq.~\eqref{eq:eq_mrmt_coef_decomp}.
\end{proof}

According to Eq.~\eqref{eq:eq_mrmt_coef_decomp}, the input $x$ is applied to at most $d$ fixed constant-multiplication networks. Each multiplexer (MUX) is controlled by the corresponding index bit $b_{\beta,\ell}$ and selects between zero and the constant product. The selected products are then summed by XOR operations. Multiple index bits can be $1$ simultaneously, so multiple products can contribute to the sum. Multiplications by zero or one can be simplified directly, and duplicate or unused products can be merged or removed during synthesis.

Algorithm~\ref{alg:mrmt_iter} gives the in-place MRMT procedure. At each recursion level, $K=X_L(\eta)$ is fixed for a fixed offset. For a configurable offset, the product is computed using the constant networks and selectors described above.

\begin{algorithm}[t]
\caption{\textsc{MRMT}$(m,\mathbf X,\eta)$}
\label{alg:mrmt_iter}
\hspace*{0.5em}\textbf{Input}:
Input length $m$ ($1\le m\le 2^q$), $\mathbf X=[x_0,x_1,\ldots,x_{m-1}]$, and offset $\eta$.\\
\hspace*{0.5em}\textbf{Output}:
$\mathbf Y=\mathbf X_{\rm pad}\mathbf T_{\eta}^{(N)}$, where $N=2^{\lceil\log_2 m\rceil}$.
\begin{algorithmic}[1]
\State Zero-pad $\mathbf X$ to length $N=2^{\lceil\log_2 m\rceil}$.
\For{$i=1$ \textbf{to} $\log_2 N$}
    \State $L\gets N/2^i$.
    \State $K\gets X_L(\eta)$.
    \Comment{In configurable mode, generate $K$ using Lemma~\ref{lem:basis_constant_decomposition}}
    \For{$k=0$ \textbf{to} $2^{i-1}-1$}
        \State $base\gets 2kL$.
        \For{$j=0$ \textbf{to} $L-1$}
            \State $x_{base+j}\gets x_{base+j}+K\cdot x_{base+j+L}$.
        \EndFor
    \EndFor
\EndFor
\State \Return $\mathbf Y\gets \mathbf X[0:N-1]$.
\end{algorithmic}
\end{algorithm}

The recursive update circuit in Algorithm~\ref{alg:mrmt_iter} routes $x_{base+j+L}$ to two branches: one retains its original value, while the other multiplies it by the coefficient $K=X_L(\eta)$ and adds the product to $x_{base+j}$. The symbol pairs at the same level share the coefficient control and process their respective input data in parallel.

Let $R(N)$ denote the number of constant multiplications or additions required by one MRMT for a fixed offset. The recursive structure gives $R(1)=0$ and $R(N)=2R(N/2)+N/2$, yielding $R(N)=(N/2)\log_2N$. The $N/2$ products between branches at each level use the same scalar weight. Compared with direct computation of the translation matrix product row by row, the recursive procedure reuses intermediate results and thus reduces the operation count. When $m<N$, the padded entries remain zero, so the associated logic can be pruned during synthesis to reduce hardware cost.

\subsection{Configurable MRMT Unit}
\label{subsec:configurable_mrmt}
\label{subsec:basis_translation}

Lemma~\ref{lem:basis_constant_decomposition} gives a method for generating the MRMT coefficients. For any coset translation, the translation matrix itself can also be factored according to the coset index. From Property~\ref{prop:translation_group},
$
\mathbf T_{\eta_a}^{(N)}\mathbf T_{\eta_b}^{(N)}
=
\mathbf T_{\eta_{a\oplus b}}^{(N)}.
$
Let $d=q-u$ and write the coset index as $\beta=\sum_{\ell=0}^{q-u-1}b_{\ell}2^{\ell}$, where $b_\ell\in\{0,1\}$.
Then
\begin{align*}
\mathbf T_{\eta_\beta}^{(N)}
=
\prod_{\ell:b_{\ell}=1}
\mathbf T_{\eta_{2^{\ell}}}^{(N)} .
\end{align*}
Since these matrices correspond to additive translations, they commute, so the order of multiplication does not affect the result.
Any $\mathbf T_{\eta_\beta}^{(N)}$ can be generated from
\begingroup
\[
\mathbf T_{\eta_{2^\ell}}^{(N)},
\qquad \ell=0,1,\ldots,d-1.
\]
\endgroup
 The configurable MRMT unit selects the constant products at each level according to Lemma~\ref{lem:basis_constant_decomposition}, without cascading multiple basis translations. When the input vector $\mathbf X_{\beta}$ and coset index $\beta$ change from block to block, the unit selects the products for the current index to compute
$
\mathbf X_{\beta}\mathbf T_{\eta_\beta}^{(N)}
$.

\subsection{Gray-Update MRMT}
\label{subsec:gray_update_arch}

When the same input polynomial is evaluated over successive cosets, the translated coefficient vector can be updated iteratively rather than recomputed in full for each coset.
Since $C$ is a power of two, the coset indices can be traversed in binary reflected Gray order. Let $\mathcal G=(g_0,g_1,\ldots,g_{C-1})$ denote this order, with $g_0=0$. Adjacent indices differ in exactly one bit, i.e., $g_{i}\oplus g_{i-1}=2^{\ell_{i}}$.
For a fixed input coefficient vector $\mathbf D$, define the translated coefficient vector as
\begingroup
\[
\mathbf Z_{g_{i}}=\mathbf D\mathbf T_{\eta_{g_{i}}}^{(N)}.
\]
\endgroup
Using the composition property of the translation matrices gives
\begingroup
\begin{align}
\mathbf Z_{g_{i}}
=
\mathbf Z_{g_{i-1}}\mathbf T_{\eta_{2^{\ell_{i}}}}^{(N)} .
\label{eq:gray_translation_update}
\end{align}
\endgroup
 Thus, each update requires only one basis translation. The position of the toggled Gray-code bit determines $\ell_{i}$ and selects the corresponding $\mathbf T_{\eta_{2^{\ell_{i}}}}^{(N)}$. The updated vector is stored in registers for the subsequent fixed evaluation transform.
At each coefficient multiplication position, a demultiplexer (DEMUX) controlled by the toggled bit position $\ell_{i}$ routes the input to one constant-multiplication network and sets the other branch inputs to zero. The branch outputs are obtained by XOR operations.
For a search restricted to coset indices $0,1,\ldots,M-1$ ($1\le M\le C$), an ordering can be constructed that visits each target index exactly once, with single-bit transitions and a starting index of 0 or 1.

When $M$ is a power of two, use binary reflected Gray order, including $(0)$ for $M=1$. Otherwise, let $a=2^{\lfloor\log_2M\rfloor}$ and recursively order $\{0,\ldots,M-a-1\}$. By induction, its first index is $\varepsilon\in\{0,1\}$. Removing the edge between 0 and 1 from the reflected Gray cycle on $\{0,\ldots,a-1\}$ gives a path with endpoints 0 and 1. Orient it from $1-\varepsilon$ to $\varepsilon$; for $a=2$, use the two indices in that order. Then append the recursively ordered indices after adding $a$ to each. The joining indices $\varepsilon$ and $a+\varepsilon$ differ only in the new highest bit. The resulting sequence starts at $1-\varepsilon$, covers every target index exactly once, and preserves single-bit transitions, completing the induction.

For example, $(1,3,2,0,4)$ is a valid order for $M=5$. If the starting index is 0, the initial coefficient vector is $\mathbf D$. If it is 1, one additional MRMT update first computes $\mathbf D\mathbf T_{\eta_1}^{(N)}$, after which the first valid output is enabled. Subsequent cosets are processed using Eq.~\eqref{eq:gray_translation_update}.
The above recurrence describes coefficient updates between successive cosets. In the grouped parallel architecture, it operates on group indices, with group $g$ corresponding to coset index $gB$ and translation offset $\eta_{gB}=\omega_{gP}$.

\begin{figure}[!t]
\centering
\begingroup
\setlength{\fboxsep}{1pt}
\setlength{\fboxrule}{0.5pt}
\includegraphics[width=\columnwidth]{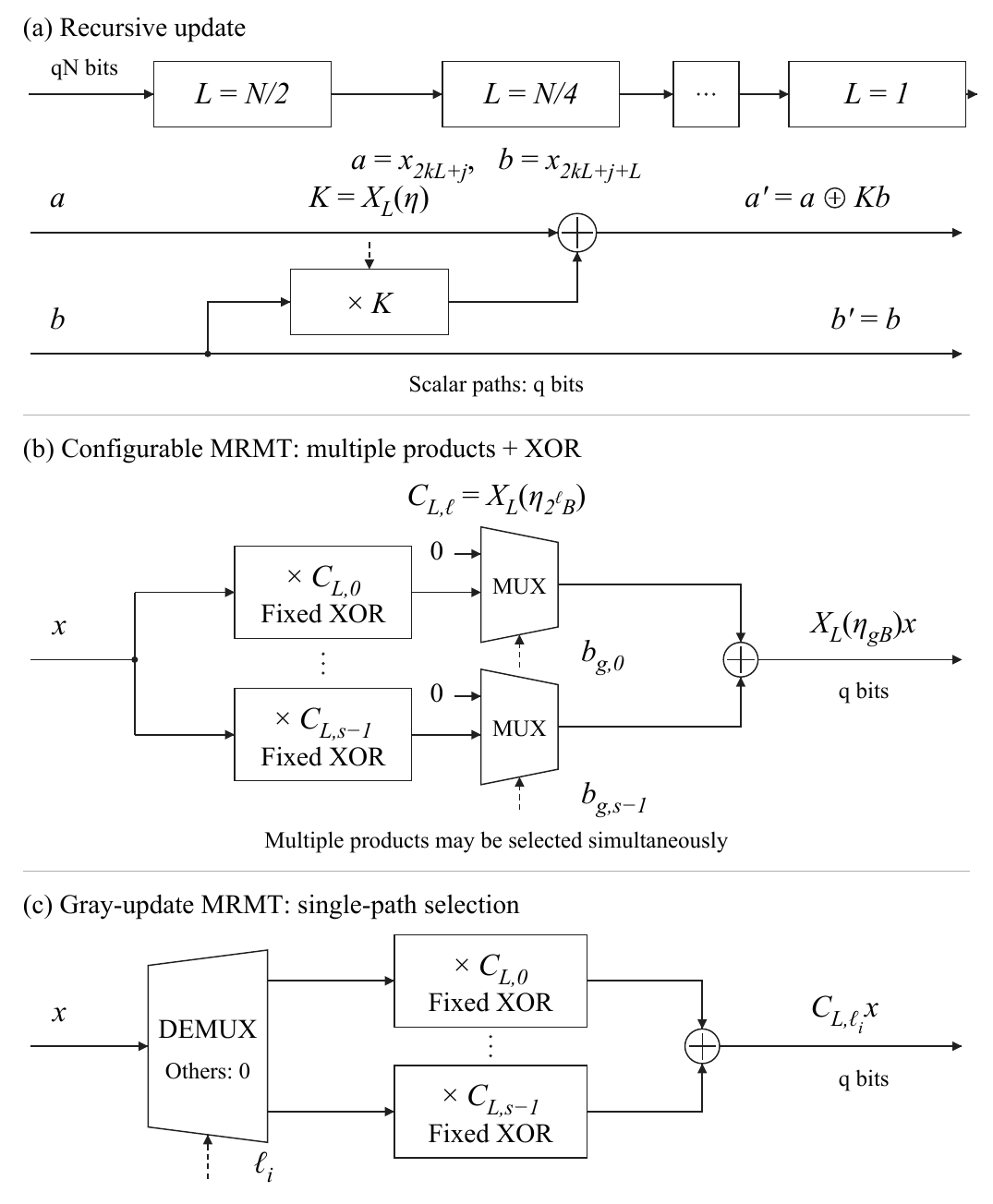}
\endgroup
\caption{MRMT circuit implementation. (a) Recursive update. (b) Configurable coefficient multiplication. (c) Gray-update coefficient multiplication.}
\label{fig:mrmt_details}
\end{figure}

Fig.~\ref{fig:mrmt_details} shows the recursive MRMT circuit and the two coefficient multiplication implementations. In Fig.~\ref{fig:mrmt_details}(a), $k$ is the block index within a recursion level. The symbols $a=x_{2kL+j}$ and $b=x_{2kL+j+L}$ correspond to the update and pass-through branches, respectively.
For the implementation with $P=BN$ symbols per group, let $s=\lceil\log_2G\rceil$ and denote the fixed constants by $C_{L,\ell}=X_L(\eta_{2^\ell B})$, $0\le\ell<s$. Fig.~\ref{fig:mrmt_details}(b) shows a scalar multiplication position in the configurable MRMT unit. Each bit $b_{g,\ell}$ of the group index $g$ selects either zero or the constant product $C_{L,\ell}x$, and the selected terms are summed by XOR operations to obtain $X_L(\eta_{gB})x$. In Fig.~\ref{fig:mrmt_details}(c), the DEMUX selects the branch corresponding to $\ell_{i}$, and XOR operations combine the branch outputs to give $C_{L,\ell_{i}}x$. Fixed constant multiplications in both circuits are implemented using XOR networks.

\section{Applications to RS Encoding and Decoding}
\label{sec:rs_applications}
In this section, we apply the proposed factorization to derive partially parallel architectures for RS systematic encoding, syndrome computation, and Chien search.

\subsection{Unified Dataflow}
\label{subsec:unified_dataflow}

We use the grouping defined above and consider shortened codes obtained by deleting data coordinates from the end of the mother code. For group index $0\le g<G$ and kernel index $0\le b<B$, the coset index is $\beta=gB+b$. Eq.~\eqref{eq:coset_matrix_relation} gives
\begin{align}
\mathbf M_{gB+b}^{(N)}=\mathbf T_{\eta_{gB}}^{(N)}\mathbf M_b^{(N)}.
\label{eq:group_shared_factorization}
\end{align}
When $P\nmid n$, the last group contains fewer than $P$ valid symbols. Encoding and syndrome computation fill the unused positions with zeros, while Chien search masks the corresponding invalid outputs.

\begin{lemma}[Placement of Shared Group Translation]
\label{lem:shared_translation_placement}
For arbitrary kernel input vectors $\mathbf a_b$ and a common coefficient vector $\mathbf d$, the inverse and forward transforms within a group satisfy
\begin{align}
\sum_{b=0}^{B-1}\mathbf a_b(\mathbf M_{gB+b}^{(N)})^{-1}
&=\left[\sum_{b=0}^{B-1}\mathbf a_b(\mathbf M_b^{(N)})^{-1}\right]\mathbf T_{\eta_{gB}}^{(N)},\label{eq:shared_inverse_reduction}\\
\mathbf d\mathbf M_{gB+b}^{(N)}
&=(\mathbf d\mathbf T_{\eta_{gB}}^{(N)})\mathbf M_b^{(N)}.\label{eq:shared_forward_broadcast}
\end{align}
\end{lemma}
\begin{proof}
Eq.~\eqref{eq:group_shared_factorization} and the involution identity give $(\mathbf M_{gB+b}^{(N)})^{-1}=(\mathbf M_b^{(N)})^{-1}\mathbf T_{\eta_{gB}}^{(N)}$. Factoring the common right-hand matrix factor out of the sum over kernels by distributivity proves Eq.~\eqref{eq:shared_inverse_reduction}. Left-multiplying Eq.~\eqref{eq:group_shared_factorization} by $\mathbf d$ proves Eq.~\eqref{eq:shared_forward_broadcast}.
\end{proof}

By Lemma~\ref{lem:shared_translation_placement}, the inverse transform can first sum the kernel outputs and then apply a single group translation to the resulting $N$-symbol vector. For the forward transform, the common coefficient vector is first translated and then fed to the $B$ fixed FFT kernels. The inverse transform kernels may have different inputs, but must share the same group offset.

\subsection{Parallel Systematic Encoding}
\label{subsec:systematic_encoding}

For encoding and syndrome computation, we consider a full-field evaluation RS mother code of length $n_0=2^q$. The code has $r=N=2^u<n_0$ parity symbols and $k_0=n_0-N$ information symbols. Each codeword is obtained by evaluating a message polynomial of degree less than $k_0$ at all field elements. Partition the codeword into $C$ coset blocks of length $N$, $\mathbf c=[\mathbf c_0,\mathbf c_1,\ldots,\mathbf c_{C-1}]$, where $\mathbf c_\beta$ is the evaluation vector on the $\beta$-th coset. According to~\cite{Lin2016RS}, $\mathbf c$ is a valid codeword if and only if
\begingroup
\begin{align}
\sum_{\beta=0}^{n_0/N-1}
\mathbf c_\beta(\mathbf M_\beta^{(N)})^{-1}
=\mathbf0.
\label{eq:check_characterization}
\end{align}
\endgroup
 Let $\mathbf c_0=\mathbf p$ be the parity block on the base subspace $V_u$, and let $\mathbf c_\beta=\mathbf d_\beta$ ($1\le\beta<C$) be the known data blocks on the remaining cosets. Eq.~\eqref{eq:check_characterization} gives
\begingroup
\begin{align}
\mathbf p
=
\left(
\sum_{\beta=1}^{C-1}
\mathbf d_\beta
\bigl(\mathbf M_\beta^{(N)}\bigr)^{-1}
\right)
\mathbf M_0^{(N)} .
\label{eq:eval_domain_encoding_original}
\end{align}
\endgroup
 To process $P$ symbols in parallel, set $\widetilde{\mathbf d}_0=\mathbf0$ and $\widetilde{\mathbf d}_\beta=\mathbf d_\beta$ ($1\le\beta<C$). Deleted data coordinates in shortened codes are still treated as zero. Grouping the cosets according to $\beta=gB+b$ and substituting Eq.~\eqref{eq:shared_inverse_reduction} into Eq.~\eqref{eq:eval_domain_encoding_original} gives
\begin{align}
\mathbf p
=
\left[
\sum_{g=0}^{G-1}
\left(
\sum_{b=0}^{B-1}
\widetilde{\mathbf d}_{gB+b}
\bigl(\mathbf M_b^{(N)}\bigr)^{-1}
\right)
\mathbf T_{\eta_{gB}}^{(N)}
\right]
\mathbf M_0^{(N)} .
\label{eq:P_eval_domain_encoding}
\end{align}

In Eq.~\eqref{eq:P_eval_domain_encoding}, the matrices $(\mathbf M_b^{(N)})^{-1}$ correspond to the $B$ fixed-coefficient IFFT kernels. After XOR reduction of the kernel outputs within each group, only one group translation is required, with offset $\eta_{gB}=\omega_{gBN}=\omega_{gP}$, $0\le g<G$.
By Lemma~\ref{lem:basis_constant_decomposition}, the MRMT coefficients can be written as
\begingroup
\begin{align*}
X_h(\eta_{gB})
=
\sum_{\ell=0}^{s-1}
b_{g,\ell} X_h(\eta_{2^\ell B}),
\end{align*}
\endgroup
where $g=\sum_{\ell=0}^{s-1}b_{g,\ell}2^\ell$ and $\eta_{2^\ell B}=\omega_{2^\ell BN}=\omega_{2^\ell P}$. Thus, each MRMT coefficient multiplication can be implemented by selecting and XOR-reducing at most $s$ constant products corresponding to the basis offsets.

\subsection{Parallel Syndrome Computation}
\label{subsec:syndrome}

Using the same parameters as systematic encoding, denote the received vector by $\mathbf r=(r_0,\ldots,r_{n_0-1})$, with deleted coordinates in shortened codes treated as zero. Let $R(x)$ be the unique interpolation polynomial satisfying $R(\omega_i)=r_i$ and $\deg R<n_0$. Following~\cite{Chen2025LCHArch}, define the syndrome polynomial $S(x)$ by
\begingroup
\begin{align}
R(x)&=S(x)X_{n_0-N}(x)+R_{\rm rem}(x),\notag\\
&\deg R_{\rm rem}<n_0-N,
\label{eq:syndrome_quotient_definition}
\end{align}
\endgroup
where $\deg S<N$ and $X_{n_0-N}$ is an element of the normalized novel polynomial basis.

If $R(x)=\sum_{j=0}^{n_0-1}\rho_jX_j(x)$, the identity $X_{n_0-N+j}(x)=X_{n_0-N}(x)X_j(x)$ ($0\le j<N$) gives $S(x)=\sum_{j=0}^{N-1}\rho_{n_0-N+j}X_j(x)$. Thus, the coefficient vector $\mathbf s_{\rm coef}=(\rho_{n_0-N},\ldots,\rho_{n_0-1})$ of $S(x)$ consists of the last $N$ coefficients of $R(x)$ in the novel polynomial basis.

Partition the received vector into coset blocks, $\mathbf r=[\mathbf r_0,\ldots,\mathbf r_{C-1}]$, where $\mathbf r_\beta$ is the received block on the coset $\omega_{\beta N}+V_u$. By the block IFFT relation~\cite{Chen2025LCHArch}, the syndrome coefficient vector satisfies
\begin{align}
\mathbf s_{\rm coef}
=
\sum_{\beta=0}^{C-1}
\mathbf r_\beta
\bigl(\mathbf M_\beta^{(N)}\bigr)^{-1}.
\label{eq:syndrome_original}
\end{align}
By Eq.~\eqref{eq:syndrome_quotient_definition}, $S(x)=0$ if and only if $\deg R<n_0-N$, meaning that the zero-padded received vector belongs to the specified RS code. Therefore, $\mathbf s_{\rm coef}=\mathbf0$ is equivalent to the parity-check condition in Eq.~\eqref{eq:check_characterization}.
Grouping the received blocks according to $\beta=gB+b$ and applying the same shared translation relation used for encoding, Eq.~\eqref{eq:shared_inverse_reduction}, gives
\begingroup
\begin{align}
\mathbf s_{\rm coef}
=
\sum_{g=0}^{G-1}
\left(
\sum_{b=0}^{B-1}
\mathbf r_{gB+b}
\bigl(\mathbf M_b^{(N)}\bigr)^{-1}
\right)
\mathbf T_{\eta_{gB}}^{(N)} .
\label{eq:P_syndrome}
\end{align}
\endgroup

The above computation gives the coefficient vector $\mathbf s_{\rm coef}$ of $S(x)$. In the LCH-FFT-based decoder, FDMA solves the key equation using evaluations of $S(x)$ on $V_u$. A fixed $N$-point FFT therefore converts $\mathbf s_{\rm coef}$ into the syndrome output $\mathbf s_{\rm eval}=(S(\omega_0),\ldots,S(\omega_{N-1}))$:
\begingroup
\begin{align}
\mathbf s_{\rm eval}=\mathbf s_{\rm coef}\mathbf M_0^{(N)}.
\label{eq:fdma_syndrome_input}
\end{align}
\endgroup

Substituting Eq.~\eqref{eq:P_syndrome} into Eq.~\eqref{eq:fdma_syndrome_input} yields the same sequence of operations as the encoding expression in Eq.~\eqref{eq:P_eval_domain_encoding}: fixed IFFTs, summation of kernel outputs, shared MRMT, accumulation across groups, and a final fixed FFT. Encoding sets the parity-block input to zero and outputs the parity symbols $\mathbf p$. Syndrome computation instead takes all received symbols, including the received parity block $\mathbf r_0$, and outputs $\mathbf s_{\rm eval}$.

\subsection{Parallel Chien Search}
\label{subsec:chien}

Chien search evaluates the error-locator polynomial at candidate field elements, reusing the same coefficient vector across all coset groups.

For a code with error-correction capability $t$, the error-locator polynomial satisfies $\deg\Lambda\le t$. Express the error-locator polynomial as
\begin{align}
\Lambda(x)
=
\sum_{j=0}^{N-1}\lambda_jX_j(x),
\qquad
\boldsymbol{\Lambda}
=
[\lambda_0,\lambda_1,\ldots,\lambda_{N-1}],
\label{eq:chien_locator_poly}
\end{align}
where $N\ge t+1$ is the transform length. When $t+1<N$, the coefficients of basis polynomials with degree greater than $t$ are zero. Since $t$ is fixed at design time, FFT and MRMT operations associated with these zero coefficients can be pruned during synthesis. The following analysis uses the full $N$-element coefficient vector.
The Chien search kernel computes the evaluation vector of the error-locator polynomial on each coset. The result for the $\beta$-th coset is
\begin{align}
\mathbf e_\beta
=
\boldsymbol{\Lambda}\mathbf M_\beta^{(N)} .
\label{eq:chien_coset_eval_original}
\end{align}

Apply the preceding Gray update to the group indices, and let $\mathcal G=(g_0,g_1,\ldots,g_{G-1})$ be an ordering that visits each group index $0,1,\ldots,G-1$ exactly once. The recursive construction in Section~\ref{subsec:gray_update_arch} gives $g_0\in\{0,1\}$; when $G$ is a power of two, binary reflected Gray order starts at $g_0=0$. Adjacent indices satisfy
\begingroup
\[
g_{i}\oplus g_{i-1}=2^{\ell_{i}},
\quad
(g_{i}B)\oplus(g_{i-1}B)=2^{\ell_{i}}B,
\quad 1\le i<G .
\]
\endgroup
 For state $g_{i}$ in the sequence, define
\begingroup
\[
\boldsymbol{\Lambda}_{g_{i}}
=
\boldsymbol{\Lambda}\mathbf T_{\eta_{g_{i}B}}^{(N)} .
\]
\endgroup
If $g_0=0$, the initial state is $\boldsymbol{\Lambda}_{g_0}=\boldsymbol{\Lambda}$. If $g_0=1$, one MRMT update computes $\boldsymbol{\Lambda}_{g_0}=\boldsymbol{\Lambda}\mathbf T_{\eta_B}^{(N)}$ before the first valid group output.

 By Eq.~\eqref{eq:group_shared_factorization}, the output of each fixed kernel in this state is
\begingroup
\begin{align}
\mathbf e_{g_{i}B+b}
=
\boldsymbol{\Lambda}_{g_{i}}\mathbf M_b^{(N)},
\qquad 0\le b<B .
\label{eq:chien_p_parallel_gray_eval}
\end{align}
\endgroup
 By Property~\ref{prop:translation_group}, the coefficient update between adjacent states is
\begingroup
\begin{align}
\boldsymbol{\Lambda}_{g_{i}}
=
\boldsymbol{\Lambda}_{g_{i-1}}
\mathbf T_{\eta_{2^{\ell_{i}}B}}^{(N)} .
\label{eq:chien_p_parallel_gray_update}
\end{align}
\endgroup
Each group transition therefore requires a single basis translation, selected by the position of the toggled Gray-code bit. The updated coefficient vector is then supplied to the $B$ fixed FFT kernels to produce $P=BN$ evaluations for the current group. After masking invalid positions in the last group, we identify the roots of $\Lambda(x)$ from zero-valued results and map them to error locations using the binary indexing of field elements.

\subsection{Hardware Architecture of the Proposed Algorithms}
\label{subsec:hardware_architecture}

\begin{figure}[!t]
\centering
\begingroup
\setlength{\fboxsep}{1pt}
\setlength{\fboxrule}{0.5pt}
\includegraphics[width=\columnwidth]{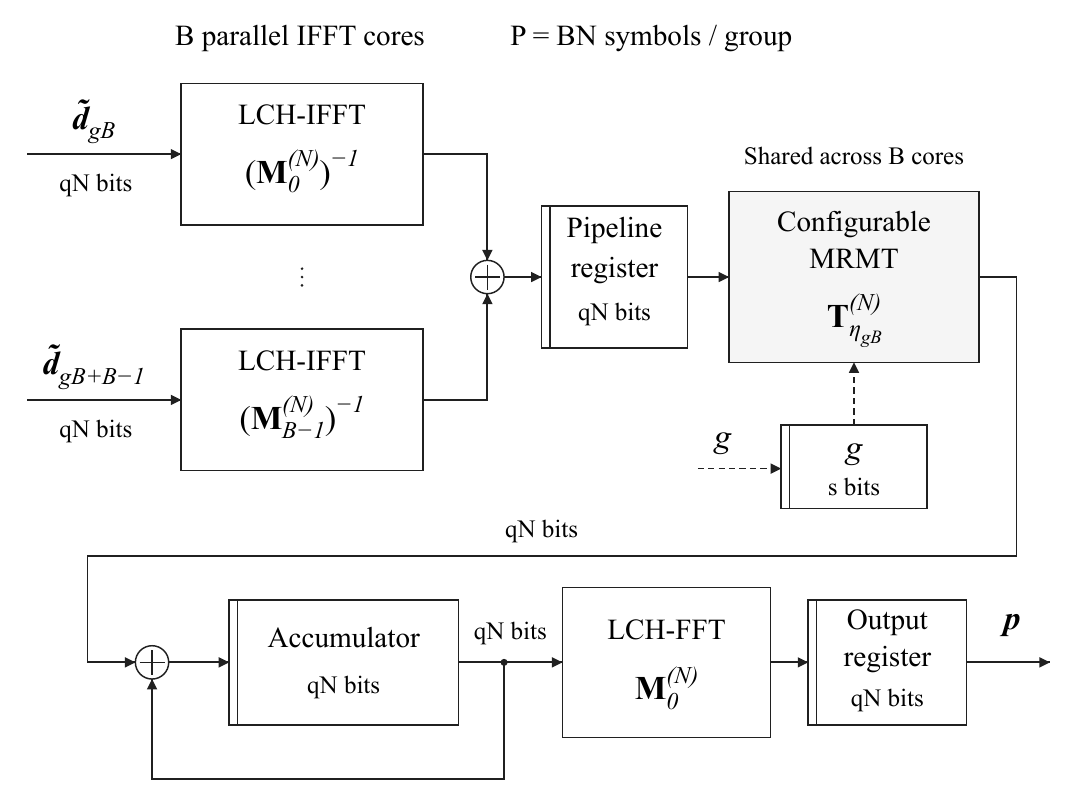}
\endgroup
\caption{Partially parallel systematic encoder ($P=BN$).}
\label{fig:p_parallel_encoding}
\end{figure}

\begin{figure}[!t]
\centering
\begingroup
\setlength{\fboxsep}{1pt}
\setlength{\fboxrule}{0.5pt}
\includegraphics[width=\columnwidth]{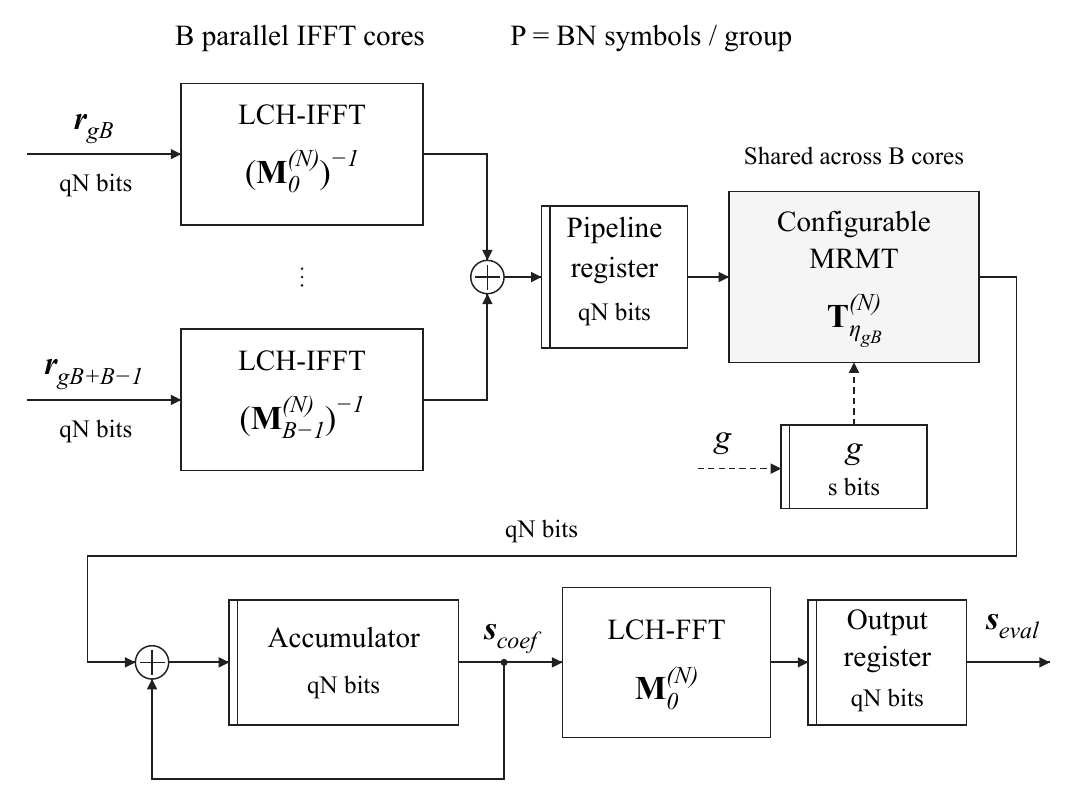}
\endgroup
\caption{Partially parallel syndrome computation ($P=BN$).}
\label{fig:p_parallel_syndrome}
\end{figure}

\begin{figure}[!t]
\centering
\begingroup
\setlength{\fboxsep}{1pt}
\setlength{\fboxrule}{0.5pt}
\includegraphics[width=\columnwidth]{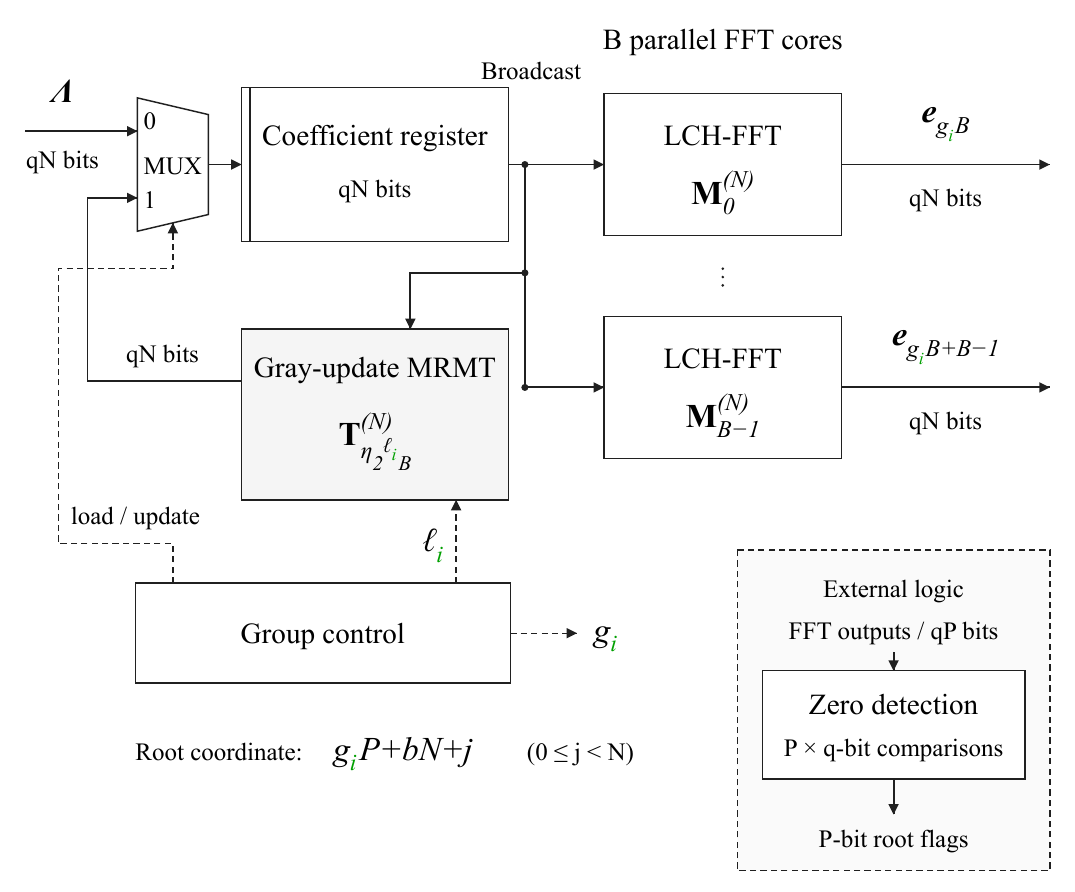}
\endgroup
\caption{Coefficient register and feedback structure for parallel Chien search ($P=BN$).}
\label{fig:p_parallel_chien}
\end{figure}

Figs.~\ref{fig:p_parallel_encoding}--\ref{fig:p_parallel_chien} show the proposed partially parallel hardware architectures for RS systematic encoding, syndrome computation, and Chien search, respectively. Each uses $B$ parallel fixed $N$-point transform kernels and one shared MRMT unit, with $P=BN$ and a data width of $qN$ bits per kernel and MRMT unit. Encoding and syndrome computation also require a final fixed FFT.

In Fig.~\ref{fig:p_parallel_encoding}, the $B$ fixed IFFT kernels process the input blocks of group $g$ in parallel. Input symbols at positions reserved for parity symbols or removed by shortening are set to zero. The kernel outputs are added symbolwise to form an $N$-symbol coefficient vector, which is stored in a $qN$-bit register. With the group index $g$ aligned with the registered data, the shared configurable MRMT right-multiplies this vector by $\mathbf T_{\eta_{gB}}^{(N)}$ to perform the corresponding coefficient translation.
An $N$-symbol accumulator, cleared before the first valid group of each codeword, sums the MRMT outputs over $G$ groups. The final fixed FFT then generates $\mathbf p$ for the output register. The accumulator register feeds both the feedback adder and the final FFT.

The syndrome datapath in Fig.~\ref{fig:p_parallel_syndrome} uses the same register placement but processes all received symbols. After accumulation, the final FFT converts $\mathbf s_{\rm coef}$ to $\mathbf s_{\rm eval}$ according to Eq.~\eqref{eq:fdma_syndrome_input}.

For Chien search, the MUX in Fig.~\ref{fig:p_parallel_chien} selects the initial vector $\boldsymbol\Lambda$ or the MRMT feedback as input to the $qN$-bit coefficient register. Loading $\boldsymbol\Lambda$ gives the initial state for $g_0=0$; $g_0=1$ requires one MRMT update before the first valid output. The registered vector feeds the $B$ fixed FFT kernels for parallel evaluation and the shared Gray-update MRMT for coefficient updates. The toggled-bit position $\ell_i$ selects the basis translation for each update.
Each target group produces $P$ field evaluations ($qP$ bits). External zero detectors, shown in the dashed box, test each $q$-bit value and produce $P$ root flags. Output $j$ of kernel $b$ corresponds to coordinate $g_{i}P+bN+j$, where $0\le j<N$. 

In Figs.~\ref{fig:p_parallel_encoding}--\ref{fig:p_parallel_chien}, solid lines denote data connections, dashed lines denote control signals, and filled dots mark wire junctions. Circled plus signs denote symbolwise finite-field addition. In the encoder and syndrome computation circuits, the group-offset control signal uses $s=\lceil\log_2G\rceil$ bits and selects the MRMT translation for the current valid input group. Compared with~\cite{Zhang2026RM}, we further reduce translation hardware by sharing one MRMT after IFFT output summation for syndrome computation and using one basis translation per Gray-code update for Chien search.

\section{Complexity and Hardware Evaluation}
\label{sec:complexity}

This section derives arithmetic counts for the FFT-based architectures and compares their hardware implementations with matrix-decomposition architectures. FPGA and ASIC results quantify resource utilization, timing, and estimated power. Separate ablation comparisons evaluate the effects of recursion and sharing.

\subsection{Computational Complexity Analysis}

Let
\begin{align}
\mathcal T(N)=\frac{N}{2}\log_2N
\label{eq:butterfly_positions}
\end{align}
denote the nominal number of multiplication positions in an $N$-point FFT/IFFT kernel. Each kernel also requires $2\mathcal T(N)$ finite-field additions, while one MRMT requires $\mathcal T(N)$ constant multiplications and the same number of additions. Let $M$, $A$, and $\mathcal M$ denote, respectively, the numbers of multiplication positions, finite-field additions, and constant-multiplication networks required to support all group offsets in the unrolled datapath.

GenMul-FFT and SelConst-FFT retain the LCH-FFT butterfly structure and differ in the implementation of coefficient multiplication. The former uses general-purpose polynomial-basis multipliers; the latter uses constant products, selectors, and XOR adders. The Vandermonde matrix decomposition (VMD) architecture follows~\cite{Tang2024VLSI}, and the RM architecture follows~\cite{Zhang2026RM}. The proposed architecture uses fixed FFT/IFFT kernels and a shared MRMT unit.

In a fully unrolled datapath, each general-purpose multiplier occupies one multiplication position, and $M_{\mathrm g}$ counts these multiplier units. The internal AND, XOR, and modular reduction logic is included in the multiplier unit and is not counted separately in $A$. A fixed constant multiplication can be implemented as an XOR network, and a configurable coefficient multiplication position may contain several such networks. Therefore, $M$ and $\mathcal M$ are counted separately, with general-purpose multipliers excluded from $\mathcal M$. The nominal counts retain multiplications by zero and one, as well as repeated expressions. $M_{\mathrm c}$ counts the nontrivial constant-product terms in the expanded datapath after coefficient simplification. Synthesized resource utilization also depends on logic simplification, registers, and interconnect.

\subsubsection{Chien Search}
\label{subsec:counting}

For $B$ parallel kernels, the numbers of multiplication positions and field additions in GenMul-FFT are, respectively,
\begin{align}
M_{\rm gen}=B\mathcal T(N),\qquad
A_{\rm gen}=2B\mathcal T(N).
\end{align}

SelConst-FFT implements multiplication using the affine dependence of the butterfly coefficients on the group index. Let $b_{g,\ell}$ be the $\ell$-th bit of the group index $g$, $\kappa_{\rm fix}=\kappa(0)$, and $\Delta\kappa_\ell=\kappa(2^\ell)+\kappa_{\rm fix}$. For input $x$,
\begingroup
\begin{align}
\kappa(g)x
=
\kappa_{\rm fix}x+
\sum_{\ell=0}^{s-1}b_{g,\ell}(\Delta\kappa_\ell x).
\label{eq:selconst_network}
\end{align}
\endgroup
 Each butterfly multiplication uses one fixed constant product, $s$ selectable constant products, and at most $s$ additions to combine the products. The $B$ parallel kernels contain $B\mathcal T(N)$ multiplication positions. Including the $2B\mathcal T(N)$ field additions required by the FFTs gives
\begingroup
\begin{align}
M_{\rm sel}&=B\mathcal T(N),\\
\mathcal M_{\rm sel}&=(1+s)B\mathcal T(N),
\label{eq:selconst_fullcount}\\
A_{\rm sel}&=(2+s)B\mathcal T(N).
\end{align}
\endgroup
 Of these networks, $sB\mathcal T(N)$ implement the selectable products controlled by the group index.

In the proposed Chien search architecture, one Gray-update MRMT unit supplies the translated coefficient vector to $B$ fixed FFT kernels. The numbers of multiplication positions and field additions are therefore
\begingroup
\begin{align}
M_{\rm prop}&=(B+1)\mathcal T(N),\\
A_{\rm prop}&=(2B+1)\mathcal T(N).
\label{eq:proposed_positions}
\end{align}
\endgroup

Each group transition applies only one basis translation selected by the toggled Gray-code bit, but the MRMT unit still requires constant-multiplication networks for all $s$ basis translations. Including the $B$ fixed FFT kernels, the total number of constant-multiplication networks $\mathcal M_{\rm prop}$ satisfies
\begingroup
\begin{align}
\mathcal M_{\rm prop}\le(B+s)\mathcal T(N).
\label{eq:proposed_bankcount}
\end{align}
\endgroup

The following counts retain constant multiplications with coefficients zero or one. Under this counting convention, the difference in the numbers of constant-multiplication networks between SelConst-FFT and the proposed Chien search architecture satisfies
\begingroup
\begin{align}
\mathcal M_{\rm sel}-\mathcal M_{\rm prop}
\ge s(B-1)\mathcal T(N).
\label{eq:shared_network_saving}
\end{align}
\endgroup
 The coefficient vector updated by one MRMT unit is shared by $B$ fixed FFT kernels, eliminating the replication of selectable constant-multiplication networks in individual SelConst-FFT kernels. The lower bound on network savings increases with $B$ and $s$. This bound is zero when $B=1$ or $G=1$.
When the coefficient translation matrix is expanded directly, its recursive block structure gives at most $3^u$ structurally nonzero entries, of which $N$ are unit diagonal entries. Direct computation therefore requires at most $3^u-N$ off-diagonal products and the same number of field additions, whereas the recursive form requires only $uN/2$ multiplication positions and additions.

\subsubsection{Syndrome Computation and Systematic Encoding}

The syndrome computation datapath consists of $B$ fixed IFFT kernels, logic for summing the kernel outputs, one configurable MRMT unit, an accumulator across groups, and a final fixed FFT. The final FFT converts the accumulated coefficients to syndrome evaluations on the base subspace for key-equation solving by FDMA. Systematic encoding uses the same sequence of operations, with the final FFT producing parity symbols. The two therefore have identical nominal arithmetic counts.

The total number of multiplication positions in the fixed IFFT kernels, MRMT, and final FFT is
\begingroup
\begin{align}
M_{\rm syn}=M_{\rm enc}=(B+2)\mathcal T(N).
\end{align}
\endgroup
 Including the constant-multiplication networks for all $s$ basis offsets gives
\begingroup
\begin{align}
\mathcal M_{\rm syn}=\mathcal M_{\rm enc}
\le(B+s+1)\mathcal T(N).
\end{align}
\endgroup

Summation of the kernel outputs and accumulation across groups require $(B-1)N+N=BN$ field additions in total. For $s\ge1$, combining the constant products at each coefficient multiplication position in the configurable MRMT requires at most $s-1$ field additions. Including the IFFTs, MRMT updates, and final FFT, the total field-addition count satisfies
\begingroup
\begin{align}
A_{\rm syn}=A_{\rm enc}
&\le(2B+s+2)\mathcal T(N)+BN.
\label{eq:encoding_total_additions}
\end{align}
\endgroup
 The final FFT is executed once per codeword, and its hardware count does not increase with the number of parallel kernels $B$.
The number of constant-multiplication networks is $O((B+s)N\log_2N)$ for the proposed architecture and $O(B(1+s)N\log_2N)$ for SelConst-FFT.

The datapaths in Figs.~\ref{fig:p_parallel_encoding} and~\ref{fig:p_parallel_syndrome} register the sum of the kernel outputs in $qN$ bits and align the $\lceil\log_2G\rceil$-bit group-offset control with the registered data. The accumulation state and final output each occupy $qN$ bits. This pipeline partitioning does not change the finite-field arithmetic counts above.

\begin{table*}[t]
\centering\small
\caption{Arithmetic counts and processing cycles of the FPGA implementations.}
\label{tab:local_arithmetic_counts}
\begin{tabular}{cllrrrr}
\toprule
$P$ & Operation & Architecture & $M_{\mathrm g}$ & $M_{\mathrm c}$ & $A$ & Cycles\\
\midrule
32 & Systematic encoding / Syndrome computation & Proposed MRMT+FFT & \textbf{0} & \textbf{162} & \textbf{290} & \textbf{10}\\
32 & Systematic encoding / Syndrome computation & GenMul-FFT~\cite{Chen2025LCHArch} & 64 & 17 & 209 & 9\\
32 & Systematic encoding / Syndrome computation & SelConst-FFT & 0 & 258 & 386 & 9\\
32 & Syndrome computation & RM~\cite{Zhang2026RM} & 0 & 420 & 516 & 10\\
32 & Syndrome computation & VMD~\cite{Tang2024VLSI} & 0 & 381 & 491 & 10\\
32 & Systematic encoding & RM~\cite{Zhang2026RM} & 0 & 647 & 730 & 11\\
32 & Systematic encoding & VMD~\cite{Tang2024VLSI} & 0 & 608 & 705 & 11\\
32 & Chien search & Proposed MRMT+FFT & \textbf{0} & \textbf{145} & \textbf{145} & \textbf{9}\\
32 & Chien search & GenMul-FFT~\cite{Chen2025LCHArch} & 64 & 0 & 128 & 8\\
32 & Chien search & SelConst-FFT & 0 & 241 & 305 & 8\\
32 & Chien search & RM~\cite{Zhang2026RM} & 0 & 420 & 484 & 10\\
32 & Chien search & VMD~\cite{Tang2024VLSI} & 0 & 381 & 458 & 10\\
\midrule
64 & Systematic encoding / Syndrome computation & Proposed MRMT+FFT & \textbf{0} & \textbf{194} & \textbf{418} & \textbf{6}\\
64 & Systematic encoding / Syndrome computation & GenMul-FFT~\cite{Chen2025LCHArch} & 128 & 17 & 369 & 5\\
64 & Systematic encoding / Syndrome computation & SelConst-FFT & 0 & 386 & 610 & 5\\
64 & Syndrome computation & RM~\cite{Zhang2026RM} & 0 & 485 & 693 & 6\\
64 & Syndrome computation & VMD~\cite{Tang2024VLSI} & 0 & 729 & 982 & 6\\
64 & Systematic encoding & RM~\cite{Zhang2026RM} & 0 & 712 & 907 & 7\\
64 & Systematic encoding & VMD~\cite{Tang2024VLSI} & 0 & 956 & 1196 & 7\\
64 & Chien search & Proposed MRMT+FFT & \textbf{0} & \textbf{177} & \textbf{273} & \textbf{5}\\
64 & Chien search & GenMul-FFT~\cite{Chen2025LCHArch} & 128 & 0 & 256 & 4\\
64 & Chien search & SelConst-FFT & 0 & 369 & 497 & 4\\
64 & Chien search & RM~\cite{Zhang2026RM} & 0 & 485 & 628 & 6\\
64 & Chien search & VMD~\cite{Tang2024VLSI} & 0 & 729 & 917 & 6\\
\bottomrule
\end{tabular}
\par\smallskip
\begin{minipage}{0.96\textwidth}
\footnotesize
$P$ denotes parallelism, and $M_{\mathrm g}$, $M_{\mathrm c}$, and $A$ denote the numbers of general-purpose finite-field multipliers, nontrivial constant-product terms, and finite-field additions, respectively. Cycles denotes the processing cycle count.
\end{minipage}
\end{table*}

Table~\ref{tab:local_arithmetic_counts} gives the arithmetic counts for $n=256$, $N=16$, and $P\in\{32,64\}$ over $\mathbb F_{2^8}$, excluding multiplications by zero and one. For each FFT architecture, encoding and syndrome computation have the same arithmetic counts and are listed together.

The proposed datapaths require fewer nontrivial constant multiplications and field additions than the RM and VMD implementations. Processing cycles are counted from the first accepted input group to the final valid output, including the starting cycle; for Chien search, counting begins at the start edge.

\subsection{FPGA Implementation Results}

The experiments use $\mathbb F_{2^8}$ with primitive polynomial 0x11D and ordered basis $(1,x,\ldots,x^7)$, with $n=256$, $N=16$, and $P\in\{32,64\}$. Encoding and syndrome computation use the $(256,240)$ RS code, while Chien search evaluates a polynomial with 16 coefficients at all 256 field elements.

The comparison includes the proposed MRMT+FFT, GenMul-FFT, SelConst-FFT, RM~\cite{Zhang2026RM}, and VMD~\cite{Tang2024VLSI}. The VMD-based encoder and syndrome computation circuit are extensions of the corresponding matrix decomposition method. The FFT-based syndrome computation circuits output the evaluation vector $\mathbf s_{\rm eval}$, which can be used directly as the input to FDMA, whereas the RM and VMD circuits output the syndrome vector defined by the Vandermonde parity-check matrix. Since complete encoding and decoding implementations are available for each method in its respective mathematical representation, conversion to a common output representation is unnecessary. We therefore compare the circuits in their native representations, excluding output representation conversion and subsequent decoding circuitry.

All designs are synthesized, placed, and routed using Vivado 2021.1 for the xc7vh870tflg1932-1 FPGA under a 10 ns clock constraint. Implementations of the same operation use identical test wrappers and timing constraints. Table~\ref{tab:fpga_results} reports LUT and flip-flop (FF) utilization, worst negative slack (WNS) for setup timing, and worst hold slack (WHS).

\begin{table*}[t]
\centering\small
\setlength{\tabcolsep}{2pt}
\renewcommand{\arraystretch}{1.1}
\caption{Post-route FPGA resource utilization and timing for the three operations.}
\label{tab:fpga_results}
\label{tab:fpga_encoder_main}
\label{tab:fpga_syndrome_main}
\label{tab:fpga_chien_main}
\label{tab:encoder_synthesis_results}
\label{tab:syndrome_synthesis_results}
\label{tab:chien_synthesis_results}
\begin{tabular}{clrrrrrrrrrrrr}
\toprule
 & & \multicolumn{4}{c}{Systematic encoding} & \multicolumn{4}{c}{Syndrome computation} & \multicolumn{4}{c}{Chien search}\\
\cmidrule(lr){3-6}\cmidrule(lr){7-10}\cmidrule(lr){11-14}
$P$ & Architecture & LUT & FF & WNS & WHS & LUT & FF & WNS & WHS & LUT & FF & WNS & WHS\\
\midrule
32 & Proposed MRMT+FFT & \textbf{2492} & \textbf{913} & \textbf{0.429} & \textbf{0.053} & \textbf{2492} & \textbf{913} & \textbf{0.429} & \textbf{0.053} & \textbf{1956} & \textbf{563} & \textbf{0.429} & \textbf{0.103}\\
32 & GenMul-FFT~\cite{Chen2025LCHArch} & 3612 & 665 & 0.253 & 0.080 & 3586 & 669 & 0.378 & 0.076 & 3420 & 576 & 0.141 & 0.072\\
32 & SelConst-FFT & 3070 & 655 & 0.429 & 0.052 & 3070 & 655 & 0.270 & 0.052 & 2659 & 566 & 0.429 & 0.092\\
32 & RM~\cite{Zhang2026RM} & 3813 & 1029 & 0.429 & 0.065 & 2876 & 900 & 0.429 & 0.054 & 2754 & 563 & 0.429 & 0.076\\
32 & VMD~\cite{Tang2024VLSI} & 2939 & 1053 & 0.429 & 0.078 & 2117 & 924 & 0.429 & 0.054 & 2190 & 1185 & 0.429 & 0.058\\
\midrule
64 & Proposed MRMT+FFT & \textbf{3209} & \textbf{1166} & \textbf{0.429} & \textbf{0.044} & \textbf{3209} & \textbf{1166} & \textbf{0.429} & \textbf{0.044} & \textbf{2675} & \textbf{852} & \textbf{0.429} & \textbf{0.055}\\
64 & GenMul-FFT~\cite{Chen2025LCHArch} & 5385 & 928 & 0.087 & 0.059 & 5416 & 928 & 0.191 & 0.059 & 4704 & 873 & 0.249 & 0.075\\
64 & SelConst-FFT & 4820 & 924 & 0.373 & 0.077 & 4789 & 924 & 0.429 & 0.081 & 4106 & 859 & 0.429 & 0.055\\
64 & RM~\cite{Zhang2026RM} & 4333 & 1496 & 0.429 & 0.038 & 3514 & 1367 & 0.429 & 0.049 & 3654 & 859 & 0.429 & 0.083\\
64 & VMD~\cite{Tang2024VLSI} & 4747 & 1564 & 0.429 & 0.065 & 3831 & 1435 & 0.429 & 0.076 & 3712 & 1979 & 0.429 & 0.067\\
\bottomrule
\end{tabular}
\par\smallskip
\begin{minipage}{0.98\textwidth}
\footnotesize
WNS and WHS are the worst setup and hold slack, respectively, in ns. Resource counts include the common test wrapper.
\end{minipage}
\end{table*}

The proposed encoder uses the fewest LUTs at both parallelisms. Relative to SelConst-FFT, LUT utilization is reduced by 18.83\% at $P=32$ and 33.42\% at $P=64$. The larger reduction at $P=64$ follows from sharing one MRMT unit as the number of parallel kernels increases, whereas SelConst-FFT replicates coefficient-processing logic in each kernel.

The proposed syndrome circuit and encoder have identical LUT and FF counts because they use the same fixed IFFT, shared MRMT, accumulation, and final FFT structure. For syndrome computation, VMD uses fewer LUTs at $P=32$, while the proposed circuit uses fewer at $P=64$. Compared with GenMul-FFT and SelConst-FFT, the proposed encoder and syndrome circuit use more FFs because of the registers between processing stages.

For Chien search, the proposed architecture supplies one Gray-updated coefficient vector to all fixed FFT kernels. Relative to SelConst-FFT, it reduces LUT utilization by 26.44\% at $P=32$ and 34.85\% at $P=64$, with FF counts close to those of GenMul-FFT, SelConst-FFT, and RM. VMD uses more FFs because of its additional pipeline registers.

\subsection{ASIC Implementation Results}

The ASIC evaluation compares the five systematic encoder architectures at $P=32$ and $P=64$. The circuits are synthesized using Yosys 0.69 and placed and routed using Innovus v20.10 with the Nangate45 standard-cell library and FreePDK45 process data. Analysis is performed at the typical process corner, 1.1 V, and $25\,^{\circ}\mathrm C$, with QRC-extracted parasitics and a 10 ns clock constraint. Area is the post-route standard-cell area of the computation core. Power is estimated at 100 MHz by vectorless analysis with a default switching activity of 0.2.

\begin{table*}[t]
\centering\small
\setlength{\tabcolsep}{5pt}
\renewcommand{\arraystretch}{1.1}
\caption{Post-route ASIC encoder results at 100 MHz.}
\label{tab:asic_encoder_main}
\label{tab:asic_results}
\label{tab:asic_encoder_results}
\begin{tabular}{clrrrrr}
\toprule
$P$ & Architecture & \makecell{Cell area\\($\mu\mathrm m^2$)} & \makecell{WNS\\(ns)} & \makecell{WHS\\(ns)} & \makecell{Estimated total\\power (mW)} & \makecell{Estimated leakage\\power (mW)}\\
\midrule
32 & Proposed MRMT+FFT & \textbf{14648.354} & \textbf{4.708} & \textbf{0.001} & \textbf{5.3753} & \textbf{0.2906}\\
32 & GenMul-FFT~\cite{Chen2025LCHArch} & 27010.704 & 5.123 & 0.010 & 7.4513 & 0.5829\\
32 & SelConst-FFT & 19976.600 & 5.258 & 0.009 & 6.6654 & 0.4254\\
32 & RM~\cite{Zhang2026RM} & 30493.442 & 5.285 & 0.000 & 12.4113 & 0.6747\\
32 & VMD~\cite{Tang2024VLSI} & 28294.420 & 5.518 & 0.000 & 7.3448 & 0.6144\\
\midrule
64 & Proposed MRMT+FFT & \textbf{17471.678} & \textbf{5.161} & \textbf{0.010} & \textbf{6.2082} & \textbf{0.3560}\\
64 & GenMul-FFT~\cite{Chen2025LCHArch} & 42419.286 & 5.068 & 0.000 & 13.1098 & 0.9289\\
64 & SelConst-FFT & 30903.348 & 5.131 & 0.010 & 11.7182 & 0.6705\\
64 & RM~\cite{Zhang2026RM} & 35421.092 & 4.941 & 0.010 & 13.9279 & 0.7823\\
64 & VMD~\cite{Tang2024VLSI} & 43834.140 & 5.583 & 0.010 & 11.9504 & 0.9667\\
\bottomrule
\end{tabular}
\end{table*}

As shown in Table~\ref{tab:asic_encoder_main}, the proposed encoder has the lowest cell area and estimated power at both parallelisms. Relative to SelConst-FFT, cell area and estimated total power are reduced by 26.67\% and 19.36\% at $P=32$, respectively; at $P=64$, the reductions increase to 43.46\% and 47.02\%. At $P=64$, the corresponding reductions relative to GenMul-FFT are 58.81\% and 52.65\%.

When parallelism increases from $P=32$ to $P=64$, the proposed encoder requires 19.27\% more cell area and 15.49\% more estimated power, compared with increases of 54.70\% and 75.81\% for SelConst-FFT. Although the number of fixed IFFT kernels increases from two to four, the shared MRMT requires only two basis offsets instead of three, and the final FFT is unchanged. This limits the growth in hardware as parallelism increases.

\begin{figure}[t]
\centering
\includegraphics[width=\columnwidth]{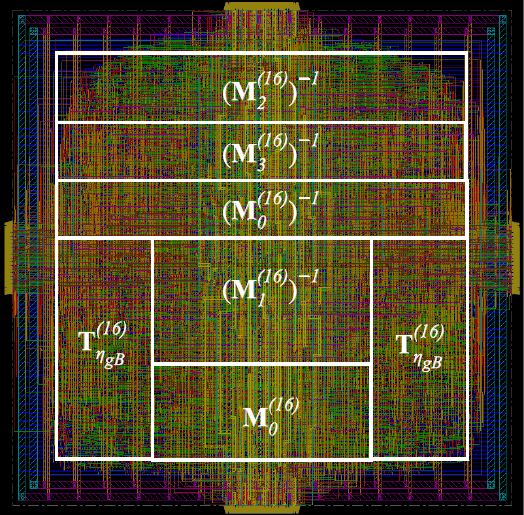}
\caption{Post-route layout of the proposed encoder at $P=64$.}
\label{fig:encoder_p64_postroute}
\end{figure}

RM also shows relatively small increases in area and power, but its cell area and estimated power remain higher than those of the proposed encoder at both parallelisms. Fig.~\ref{fig:encoder_p64_postroute} shows the layout of the proposed encoder at $P=64$ and indicates the approximate regions occupied by each computational module.

\subsection{Effects of Recursion and Sharing Across Kernels}
\label{subsec:ablation}

To evaluate the effects of recursive computation and sharing across kernels separately, we compare three implementations of the IFFT, translation, and accumulation stages of syndrome computation at $P=64$. Full sums the fixed IFFT outputs and applies one recursive MRMT. DirectShared replaces this recursive computation with direct evaluation of the translation matrix. RecursivePerKernel retains the recursive computation but places one MRMT at each IFFT output before summation.

\begin{figure}[t]
\centering
\begin{tikzpicture}[x=1.05cm,y=1.6cm,font=\scriptsize]
\draw[->] (0,0)--(6.1,0);
\draw[->] (0,0)--(0,2.2);
\foreach \v in {0,0.5,1,1.5,2} {\draw[gray!30] (0,\v)--(6,\v); \node[left] at (0,\v) {\v};}
\node[rotate=90] at (-0.65,1.1) {Normalized to Full};
\filldraw[fill=black!20,draw=black] (0.40,0) rectangle (0.73,1.000000);
\filldraw[fill=black!50,draw=black] (0.80,0) rectangle (1.13,1.284439);
\filldraw[fill=black!80,draw=black] (1.20,0) rectangle (1.53,1.516492);
\node[below,align=center] at (1,-0.04) {FPGA\\LUTs};
\filldraw[fill=black!20,draw=black] (2.40,0) rectangle (2.73,1.000000);
\filldraw[fill=black!50,draw=black] (2.80,0) rectangle (3.13,1.208167);
\filldraw[fill=black!80,draw=black] (3.20,0) rectangle (3.53,1.521322);
\node[below,align=center] at (3,-0.04) {ASIC\\cell area};
\filldraw[fill=black!20,draw=black] (4.40,0) rectangle (4.73,1.000000);
\filldraw[fill=black!50,draw=black] (4.80,0) rectangle (5.13,1.514973);
\filldraw[fill=black!80,draw=black] (5.20,0) rectangle (5.53,1.914151);
\node[below,align=center] at (5,-0.04) {ASIC\\estimated power};
\node[anchor=center,inner sep=0pt] at (3,2.4) {\colorbox{black!20}{\strut\phantom{xx}} Full\hspace{1em}\colorbox{black!50}{\strut\phantom{xx}} DirectShared\hspace{1em}\colorbox{black!80}{\strut\phantom{xx}} RecursivePerKernel};
\end{tikzpicture}
\caption{Resource and estimated-power ablation at $P=64$, normalized to Full.}
\label{fig:syndrome_ablation_p64}
\end{figure}
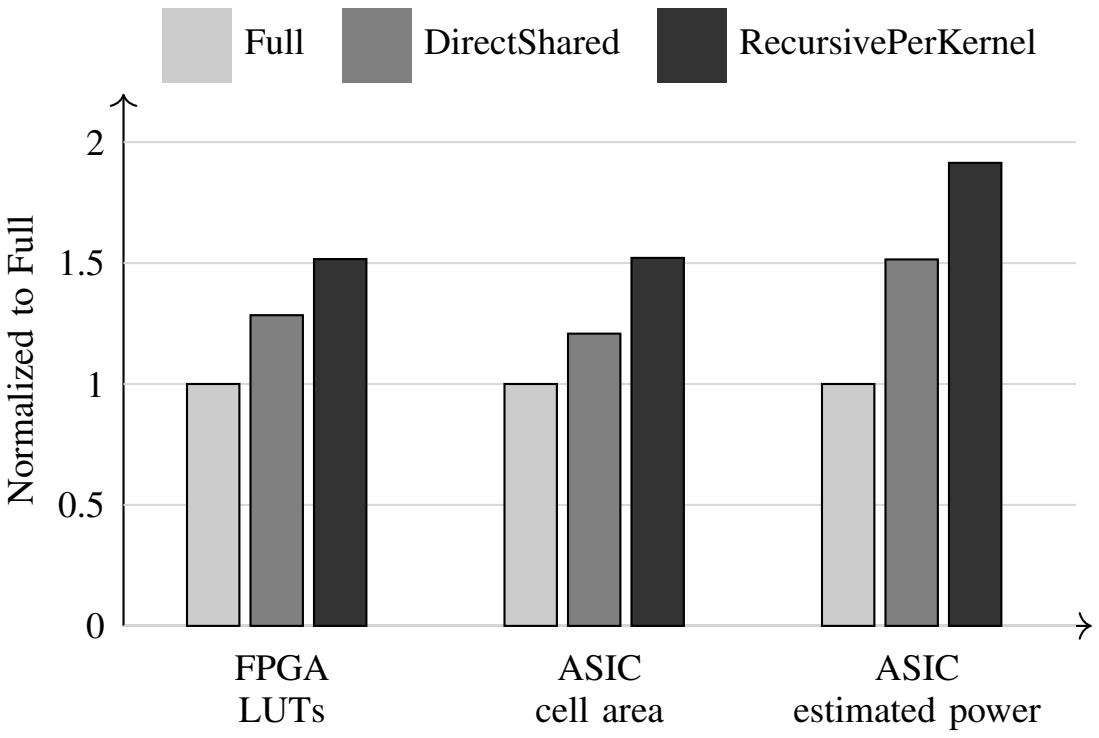

Fig.~\ref{fig:syndrome_ablation_p64} compares FPGA LUT utilization after synthesis, ASIC cell area after routing, and vectorless estimated power at 100 MHz, normalized to Full. Relative to DirectShared, Full reduces these quantities by 22.15\%, 17.23\%, and 33.99\%, respectively, showing that reusing intermediate results in recursive translation reduces resource utilization and estimated power.

Relative to RecursivePerKernel, Full reduces LUT utilization, cell area, and estimated power by 34.06\%, 34.27\%, and 47.76\%, respectively. Placing MRMT after IFFT output summation allows one shared unit to replace four separate units. The area reduction from recursion is accompanied by a smaller ASIC setup slack: 4.992 ns for Full versus 5.413 ns for DirectShared.

\section{Conclusion}
\label{sec:conclusion}
In this paper, we propose partially parallel LCH-FFT architectures for RS systematic encoding, syndrome computation, and Chien search. By factoring the coset transform matrices, we separate coefficient translation from fixed FFT/IFFT kernels. Both the fixed kernels and the MRMT use constant-multiplication networks, eliminating the need for general-purpose finite-field multipliers. Recursive MRMT reduces the multiplications and additions required for translation, while sharing the MRMT among parallel kernels further reduces duplicated constant-multiplication hardware.
FPGA and ASIC implementation results show that the proposed encoder uses fewer FPGA LUTs and has lower ASIC cell area and estimated power than the FFT-based encoders and encoders based on matrix decomposition evaluated in this work. For $P=64$, the proposed ASIC encoder uses 58.81\% less cell area and has 52.65\% lower estimated power than GenMul-FFT. Compared with SelConst-FFT, it uses 43.46\% less cell area and has 47.02\% lower estimated power.

\bibliographystyle{IEEEtran}
\bibliography{references}
\end{document}